\documentclass[preprint,12pt]{elsarticle}

\usepackage{graphicx}
\usepackage{multirow}
\usepackage{amsmath,amssymb,amsfonts}
\usepackage{amsthm}
\usepackage{mathrsfs}
\usepackage[title]{appendix}
\usepackage{xcolor}
\usepackage{textcomp}
\usepackage{url}
\usepackage{manyfoot}
\usepackage{booktabs}
\usepackage{algorithm}
\usepackage{algorithmicx}
\usepackage{algpseudocode}
\renewcommand{\algorithmicrequire}{\textbf{Input:}}
\renewcommand{\algorithmicensure}{\textbf{Output:}}	
\usepackage{listings}
\usepackage{algorithm}
\usepackage{graphicx}
\usepackage{epstopdf}
\usepackage{float}
\usepackage{subfig}
\usepackage{bm}
\usepackage{hyperref}
\biboptions{numbers,sort&compress}

\journal{Signal Processing}

\begin{document}

\begin{frontmatter}

\title{Efficient Rank-Recovery-Based Coherent Source Localization Framework for Non-Uniform FDA}

\author[label1]{Feng Shi}
\author[label1]{Shengheng Liu\corref{cor1}}
\ead{s.liu@seu.edu.cn}
\author[label1]{Hao Chi Zhang}
\author[label1]{Kaiyan Xu}
\author[label1]{\newline Le Peng Zhang}
\author[label2]{Qi Yang}

\address[label1]{School of Information Science and Engineering, Southeast University,\\ Nanjing 210096, China}
\address[label2]{College of Electronic Science and Technology, National University of Defense Technology, Changsha 410073, China}

\cortext[cor1]{Corresponding author.}

\begin{abstract}
This article addresses the problem of resolving coherent sources in non-uniform frequency diverse arrays (FDAs), where existing decoherence methods fail due to the unique geometric irregularity. We propose a novel covariance matrix reconstruction framework that enables high-resolution joint estimation of range and angle. The key innovation lies in a dual-structure recovery mechanism: First, a binary mask matrix is designed using FDA-specific space-frequency difference constraints to restore the degraded sample covariance’s Hermitian-Toeplitz structure. Atomic norm minimization is then integrated to achieve super-resolution parameter estimates, with the alternating direction method of multipliers enabling computationally efficient optimization. Theoretical analysis establishes performance bounds for covariance matrix reconstruction, while extensive simulations demonstrate the proposed method's superior estimation accuracy over conventional subspace-based approaches in coherent scenarios, while maintaining low computational complexity.
\end{abstract}


\end{frontmatter}

\section{Introduction}
\label{sec:intro}
Traditional phased array radars rely on directional gain for target detection, whereas frequency diverse arrays (FDAs) {employ} varying carrier frequency offsets across transmit antennas \cite{6737322}. This configuration generates a range-angle-dependent beam pattern, {yielding benefits} in range resolution \cite{7084678}, clutter suppression \cite{7087373}, and beam self-scanning \cite{10272262}. Conventional subspace estimation {techniques} require signals to be uncorrelated for effective performance \cite{10323157}. {Yet} in complex electromagnetic propagation and scattering environments, signal coherence {induced} by multipath propagation or adversarial jamming is often unavoidable \cite{9023994, LiuSP25}. {Such} coherence reduces the rank of the covariance matrix, which in turn {severely} degrades subspace estimation. Maximum-likelihood (ML) {approaches} \cite{10143259} and sparsity-aware methods \cite{10.1016/j.dsp.2014.02.013} exhibit robustness against highly correlated or fully coherent signals. However, ML involves multidimensional nonlinear optimization that leads to exponentially increasing computational complexity {as the number of targets grows}. Accelerated {variants such as} alternating-projection ML (ML-AP) depend heavily on initial values, risking convergence to local maxima. {Likewise}, sparse recovery becomes {unreliable when handling} multiple coherent sources due to rank deficiency in the signal matrix \cite{5550495}.

To mitigate these issues, decoherence {techniques are indispensable}. Spatial smoothing and Toeplitz matrix reconstruction are {widely used}. Spatial smoothing {partitions} the array into overlapping subarrays and utilizes {inter-subarray correlation for rank restoration. The forward-backward spatial smoothing algorithm (FBSS) \cite{17496} enhances this process with fewer subarrays through bidirectional averaging. Weighted spatial smoothing \cite{564200} addresses correlated noise at higher computational cost, while simplified spatial smoothing \cite{9917470} balances performance and complexity. Multi-stage spatial smoothing (MSS) \cite{https://doi.org/10.1049/ell2.12792} iteratively refines decorrelation by using virtual arrays, whereas augmented spatial smoothing (ASS) \cite{1} combines signal-subspace-eigenvalue-weighted self-/cross-correlation data for accuracy.}

{Toeplitz reconstruction leverages covariance matrix structure and provides another line of solutions. Eigenvector-based reconstruction \cite{18659} achieves higher resolution than spatial smoothing by leveraging steering vector linear combinations. The classical Toeplitz reconstruction-based ESPRIT-like method \cite{1545817} achieves direction-of-arrival (DoA) estimation immune to coherence, but at the cost of reduced array aperture. An improved ESPRIT-like algorithm \cite{8903265} reconstructs a partial Toeplitz matrix from half of the rows of the sample covariance matrix, utilizing more information to enhance estimation accuracy, though with added complexity.} Extensions to two-dimensional DoA estimation \cite{CHEN201748} show superior mean-square error performance compared to spatial smoothing but require prior knowledge of source number. {Full Toeplitz reconstruction \cite{6847116} instead} employs all rows of the sample covariance matrix, which enables direction estimation without \emph{a priori} information on {the source number via joint diagonalization. More recently, tensorial Hermitian–Toeplitz reconstruction \cite{9829909} exploits multi-dimensional structure to improve estimation performance}, albeit with high computational cost. This concept has been extended to two-dimensional arrays \cite{10548532}, where a four-dimensional covariance tensor is decorrelated through Toeplitz-structured tensor rearrangement of a selected tensor slice.

Non-uniform sparse arrays have attracted interest for their expanded apertures and enhanced parameter estimation \cite{9044735, 9785899, 10079101}. State-of-the-art techniques such as nuclear norm minimization (NNM) \cite{9044735} and atomic norm minimization (ANM) \cite{9785899} have been applied to coprime arrays to restore Hermitian-Toeplitz matrices for coherent direction estimation. Recent advancements further integrate moving coprime arrays with interpolation methods to achieve synthesized apertures and increased degrees of freedom (DoF), as well as decoherence capability \cite{10079101}.  However, spatial smoothing applied to uniform arrays depends on the translational invariance of steering vectors, a property inherently absent in non-uniform FDAs due to irregular element spacing. Similarly, Toeplitz reconstruction methods, which relies on the Vandermonde structure of uniform linear array manifolds, fail for non-uniform FDAs. While interpolation-based virtual array synthesis mitigates spatial non-uniformity, it introduces range-angle coupling effects, rendering Toeplitz-based decoherence strategies impractical for FDA architectures. Despite substantial research on coherent signal localization in phased arrays and MIMO systems, FDA-specific methodologies remain underdeveloped.

This work addresses these limitations by introducing a new framework for joint DoA-range estimation of coherent sources using non-uniform FDAs. The proposed scheme eliminates range-angle coupling via a specially designed non-uniform FDA structure, which enables the construction of a reference covariance matrix. By formulating ANM as a convex semidefinite programming problem, we recover a decoherenced covariance matrix, which facilitates high-resolution parameter estimation through two-dimensional multiple signal classification (2D MUSIC). This methodology circumvents traditional reliance on uniform array geometries while maintaining computational tractability and estimation accuracy. The technical contributions are summarized as follows:
\begin{itemize}
	\item[$\bullet$] We introduce a mask matrix constructed by exploiting FDA-specific
	space-frequency difference constraints, and a reference covariance matrix is computed from the degraded sample covariance.
	\item[$\bullet$] We compute a rank-recovered equivalent covariance matrix from the
	masked reference covariance by formulating an ANM problem, which
	enables high-resolution joint DoA-range estimation.
	\item[$\bullet$] We derive exact closed-form solutions for the ANM problem, which
	achieves an order-of-magnitude acceleration in computational speed compared to iterative solvers, while preserving estimation accuracy.
\end{itemize}

The remainder of this paper is organized as follows. Section \ref{s2} describes the array configuration and signal model. Section \ref{s3} designs the equivalent covariance matrix, proposes an ANM-based decoherence method with its fast computational algorithm, and demonstrates its decoherence capability.  Section \ref{s6} details the reconstruction of the covariance matrix using ANM for joint estimation, supported by theoretical analysis. Section \ref{s4} presents performance evaluation through numerical simulations, and Section \ref{s5} concludes the paper.

Notations: Matrices and vectors are respectively represented by bold uppercase and lowercase letters, with the vectors defaulting column orientation. Standard numerical sets are denoted by blackboard-bold characters:  $\mathbb{C}$ for complex numbers and $\mathbb{R}$ for real numbers. The transpose, conjugate, and conjugate transpose operations are denoted by $(\cdot)^{\mathsf{T}}$, $(\cdot)^{\rm{\ast}}$, and $(\cdot)^{\mathsf{H}}$, respectively. The trace and diagonalization operators are $\rm{Tr}(\cdot)$ and $\rm{diag}\{\cdot\}$, with $\mathbf{I}$ and $\mathbf{J}$ denoting the identity matrix and all-ones matrix, respectively. The Hadamard product is $\circ$, while $\Vert\cdot \Vert_2$ and $\Vert\cdot \Vert_{\rm{F}}$ respectively correspond to the Euclidean and Frobenius norms. Expectation is $\rm{E}[\cdot]$, and $\succeq$ denotes positive semidefiniteness. The imaginary unit is $\jmath = \sqrt{-1}$.

\section{Signal Model}
\label{s2}

\begin{figure}[h]
\centering
\includegraphics[width=0.85\linewidth]{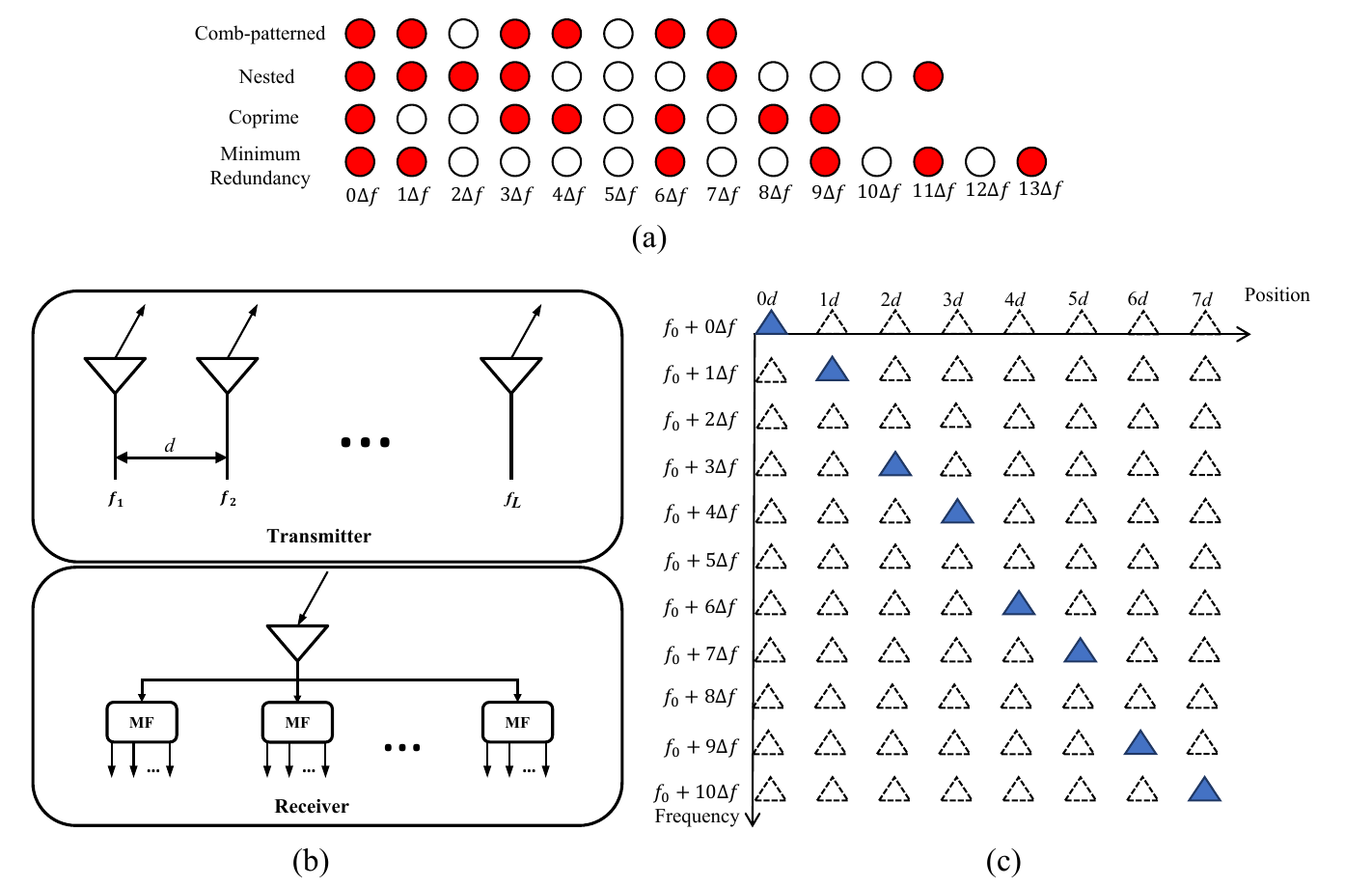}
\caption{ (a) Prototypes of several frequency structure with $L=6$. (b) Non-uniform FDA based transceiver system under investigation. (c) Illustrative example of a non-uniform FDA with $L=8$.}
\label{MODEL}
\end{figure}

We consider a uniform linear FDA with non-uniform frequency offsets.  While various sparse frequency-offset architectures, including coprime, nested, and minimum-redundancy configurations, as illustrated in Fig. \ref{MODEL} (a), have been employed in the literature, their excessive element count violates the space-frequency constraints (shown later in Section \ref{3.1}). This in turn degrades the feasibility of low-rank recovery techniques, as will be demonstrated in
Section \ref{3.2}. To address the limitation, we propose a comb-patterned FDA  space-frequency structure,  as depicted in Fig. \ref{MODEL} (b). Specifically, the design
ensures that as many elements as possible conform to the space-frequency constraints through the following configurations. The spatial position of the $l$-th transmit sensor is given by ${d_l} = (l - 1)d$ for $l = 1, 2, \ldots, L$. The transmit antenna emits narrowband electromagnetic signals at a reference carrier frequency, accompanied by specific frequency deviations. The receiver employs a matched filter (MF) bank to separate these signals.
For the carrier frequency of the $l$-th sensor, we define ${f_l}={f_0} + \frac{{3(l - 1)\Delta f}}{2}$ when $l$ is odd and ${f_l}={f_0} + \frac{{(3l - 4)\Delta f}}{2}$ when $l$ is even. Here, $L$ denotes the total number of transmit sensors, $d$ represents the spacing between adjacent sensors, typically assumed to be half the wavelength. $f_{0}$ is the reference carrier frequency, and $\Delta f$ is the unit frequency increment. To clearly illustrate the comb-patterned  FDA structure, we assume $L=8$ and sketch the non-uniform FDA model in Fig.~\ref{MODEL} (c).

Suppose that there are $K$ far-field targets located at $(\theta_k, r_k)$ for $k = 1, 2, \ldots, K$, where $\theta_k$ and $r_k$ respectively denote the DoA and range associated with the $k$-th target. The $q$-th frequency component in the radar return is given by \cite{10274614, 9770366}
\begin{equation}
	\begin{aligned}
x_q\left(t\right)=\sum_{k=1}^{K}s_k(t)\mathrm{exp}\left[-\jmath\frac{2\pi d_l\sin{\theta_k}}{\lambda_q}+\jmath\frac{4\pi (f_l-f_1)r_k}{\rm{c}}\right]+n_q(t)\\ \approx \sum_{k=1}^{K}s_k(t)\mathrm{exp}\left[-\jmath\frac{2\pi d_l\sin{\theta_k}}{\lambda}+\jmath\frac{4\pi (f_l-f_1)r_k}{\rm{c}}\right]+n_q(t),
\end{aligned}
\end{equation}
where the approximation holds under the condition $\Delta f \ll f_{0}$. Signal $s_k(t)$ corresponds to the $k$-th target's complex scattering coefficient. Parameter $\lambda_q$ denotes the wavelength of the $q$-th frequency component, and $\lambda$ represents the reference carrier wavelength. Constant $\rm{c}$ denotes the speed of electromagnetic wave propagation, and $n_q(t)$ represents the additive Gaussian white noise.

Assuming that the receive signal contains all the carrier frequency components from the transmit sensors, the receive signal model can be expressed as
\begin{equation}
\mathbf{x}\left(t\right)=\sum_{k=1}^{K}{\mathbf{a}( \theta_k, r_k)s_k(t)}+\mathbf{n}(t)={\mathbf{A}  \mathbf{s}}(t)+\mathbf{n}(t),
	\label{e3}
\end{equation}
where $\mathbf{A}=[\mathbf{a}\mathrm{(}\theta_1, r_1), \mathbf{a}\mathrm{(}\theta_2, r_2), \ldots, \mathbf{a}\mathrm{(}\theta_K, r_K)]\in\mathbb{C}^{L\times K}$ is the array manifold matrix, and $\mathbf{s}(t)=[s_1\left(t\right),s_2\left(t\right),\ldots,s_K\left(t\right)]^\mathsf{T} \in\mathbb{C}^{K\times1}$. The steering vector associated with the position $(\theta_k, r_k)$ is given by
\begin{equation}
\mathbf{a}(\theta_k, r_k)=[1,\mathrm{e}^{-\jmath\frac{2\pi d\sin{\theta_k}}{\lambda} + \jmath\frac{4\pi (f_2-f_1) r_k}{\rm{c}}}, \ldots, \mathrm{e}^{-\jmath\frac{2\pi (L-1)d\sin\theta_k}{\lambda} + \jmath\frac{4\pi (f_L-f_1) r_k}{\rm{c}}}]^\mathsf{T},
\end{equation}
where $\mathbf{n}(t)\sim \mathcal{CN}(0, \sigma_{\rm{n}}^2\mathbf{I})$ represents the additive Gaussian white noise, and $\sigma_{\rm{n}}^2$ denotes the noise power.

The covariance matrix follows $\mathbf{R}_{\rm{x}}=\mathbf{A}\mathbf{R}_{\rm{s}}\mathbf{A}^{\mathsf{H}}+\sigma_{\rm{n}}^2\mathbf{I}$, and $\mathbf{R}_{\rm{s}}=\mathrm{E}\left[\mathbf{s}(t)\mathbf{s}^{\mathsf{H}}(t)\right]$. In the real world, the covariance matrices are obtained via sample estimation $\mathbf{\hat{R}}_{\rm{x}}=\frac{1}{T}\sum_{t=1}^{T}\mathbf{x}(t)\mathbf{x}^{\mathsf{H}}(t)$, where $T$ represents the snapshot count. For mutually independent signal sources, $\mathbf{R}_{\rm{s}}=$diag$\{q_1,q_2,\ldots,q_K\}$, where $ q_i$ represents the $i$-th source's power. We readily find that the rank of the matrix $\mathbf{R}_{\rm{x}}$ is $K$, and it is equal to the source count.

For coherent signal sources, the receive signal is represented as $\mathbf{s}(t) = \boldsymbol{\beta} s_0 (t)$, where $s_0(t)$ denotes the reference signal and $\boldsymbol{\beta} =[\beta_1, \beta_2, \ldots, \beta_K]^\mathsf{T}$ is the coherent coefficient vector. The coherence coefficient for the $k$-th scatterer can be further expressed as $\beta_k = \eta_ke^{\Delta\phi_k}$, where $\eta_k$ is the attenuation factor and $\Delta\phi_k$ is  the phase difference relative to the reference signal. Under this model, the covariance matrix $\mathbf{R}_{\rm{x}}=p_0\mathbf{A}\boldsymbol{\beta}\boldsymbol{\beta}^{\mathsf{H}}\mathbf{A}^{\mathsf{H}}+\sigma_{\rm{n}}^2\mathbf{I}$  becomes a rank-deficient matrix, where $p_0 = \mathrm{E}\left[s_0(t)s_0^{\ast}(t)\right]$ is the reference signal power. As a result, the covariance matrix $\mathbf{R}_{\rm{x}}$ cannot be directly used for joint estimation of range and azimuth angle.

\section{Proposed Scheme}
\label{s3}
	
In the following, we present a joint range-DoA estimation method based on the reconstruction of a decoherent equivalent covariance matrix. To achieve decoherence in non-uniform FDAs, we introduce an equivalent covariance matrix and demonstrate that it is a full-rank matrix, enabling decoherence. Additionally, we outline a signal processing framework to recover the equivalent covariance matrix. Once the equivalent covariance matrix is  obtained, a traditional subspace estimation methods is employed for the joint estimation of range and DoA for coherent targets.

\subsection{Equivalent Covariance Matrix}
\label{3.1}

In this subsection, we first construct a non-Toeplitz equivalent covariance matrix from the array manifold matrix $\mathbf{A}$. For the covariance matrice $\mathbf{R}_{\rm{x}}$, its first column is defined as vector $\mathbf{v}\in \mathbb{C}^{L\times 1} $, and the $l$-th element in $\mathbf{v}$ is expressed as
\begin{equation}
\begin{aligned}
\mathbf{v}(l)=\mathbf{A}_l\mathbf{Q}\mathbf{A}^{\mathsf{H}}_1+\sigma_{\rm{n}}^2\delta(l,1),
\end{aligned}
\label{10}
\end{equation}
where $\delta(l,1)= \left\{\begin{aligned}
		1,\;\;\;\;\;l=1\;\;\;\; \\
		0,\;\;\rm{otherwise}
	\end{aligned}\right.$. $\mathbf{A}_l$ represents the $l$-th row of the array manifold matrix $\mathbf{A}$, and $\mathbf{Q}={\mathrm{diag}}\{q_1, q_2, \ldots, q_K\}$. Thus, we can rewrite the manifold matrix $\mathbf{A}$ as
$\mathbf{A}=\left[\begin{matrix}
			\mathbf{A}_1 &
			\mathbf{A}_2 &
			\ldots      &
			\mathbf{A}_L
		\end{matrix}\right]^{\mathsf{T}}$. Therefore, using the matrix $\mathbf{A}$, we can construct the equivalent covariance matrix $\mathbf {R}_{\rm{v}}$ as follows:
\begin{equation}
\begin{aligned}	\mathbf{R}_{\rm{v}}&=\mathbf{A}\mathbf{Q}\mathbf{A}^{\mathsf{H}}\\&=\left[\begin{matrix}
			\mathbf{A}_1\mathbf{Q}\mathbf{A}^{\mathsf{H}}_1 & \mathbf{A}_1\mathbf{Q}\mathbf{A}^{\mathsf{H}}_2& \ldots&\mathbf{A}_1\mathbf{Q}\mathbf{A}^{\mathsf{H}}_L \\
				\mathbf{A}_2\mathbf{Q}\mathbf{A}^{\mathsf{H}}_1 &\mathbf{A}_2\mathbf{Q}\mathbf{A}^{\mathsf{H}}_2& \ldots&\mathbf{A}_2\mathbf{Q}\mathbf{A}^{\mathsf{H}}_L \\
				\vdots  &   \vdots & \ddots &\vdots \\
				\mathbf{A}_L\mathbf{Q}\mathbf{A}^{\mathsf{H}}_1 &\mathbf{A}_L\mathbf{Q}\mathbf{A}^{\mathsf{H}}_2& \ldots&\mathbf{A}_L\mathbf{Q}\mathbf{A}^{\mathsf{H}}_L
			\end{matrix}\right].
\end{aligned}
\label{b}
\end{equation}
	
Focusing on the diagonal elements of this matrix, $\mathbf{A}_l\mathbf{Q}\mathbf{A}^{\mathsf{H}}_l$ can be written as
\begin{equation}
\begin{aligned}
		\mathbf{A}_l\mathbf{Q}\mathbf{A}^{\mathsf{H}}_l=&\begin{bmatrix}
			\mathrm{e}^{-\jmath\frac{2\pi d_l\sin{\theta_1}}{\lambda}+\jmath\frac{4\pi (f_l-f_1)r_1}{\rm{c}}}& \ldots & \mathrm{e}^{-\jmath\frac{2\pi d_l\sin\theta_K}{\lambda}+\jmath\frac{4\pi (f_l-f_1)r_K}{\rm{c}}}
		\end{bmatrix}\\&\cdot\mathbf{Q}\begin{bmatrix}\mathrm{e}^{\jmath\frac{2\pi d_l\sin{\theta_1}}{\lambda}-\jmath\frac{4\pi (f_l-f_1)r_1}{\rm{c}}}\\ \vdots \\ \mathrm{e}^{\jmath\frac{2\pi d_l\sin\theta_K}{\lambda}-\jmath\frac{4\pi(f_l-f_1)r_K}{\rm{c}}}
		\end{bmatrix}=\sum_{i=1}^{K}q_i.
\end{aligned}
\end{equation}
	
Thus, all diagonal elements in $\mathbf{R}_{\rm{v}}$ are equal, which implies the following:
	
\textit{Remark} $1$: Unlike other matrix recovery methods used for decoherence in uniform linear arrays, which aim to recover a Toeplitz matrix, the equivalent covariance matrix we propose is a \textit{non-Toeplitz} matrix. We will subsequently prove that it can be used for joint range and angle estimation of coherent sources.
	
\textit{Remark} $2$: Regardless of the signal correlation, since $\mathbf{Q}$ is a diagonal matrix with $K$ non-zero diagonal elements, its rank is $K$. Moreover, because $\mathbf{A}$ is a full column-rank matrix with rank $K$, the product $\mathbf{R}_{\rm{v}}$ also has rank $K$, meaning that complete decoherence of the coherent sources is achieved.
	
To achieve full decoherence of the coherent sources, we need to recover the equivalent covariance matrix ${\mathbf R}_{\mathrm v}$.	Under low-noise conditions for the non-uniform FDA shown in  Fig.~\ref{MODEL} (c), the elements that satisfy the condition $\left(|d_i-d_j|,|f_i-f_j|\right) = (d_l-d_1,f_l-f_1), 1 \le l, i, j \le L $ in the equivalent covariance matrix can be approximated by $\mathbf{v}(l)$. Therefore, $\mathbf{v}(l)$  reconstructs the reference covariance matrix via the following procedure.
	
First, we use $\mathbf{v}(l)$ to construct a Hermitian-Toeplitz matrix $\mathbf {R}_{\mathrm m}$, formulated as
\begin{equation}
\mathbf{R}_{\rm{m}} = \begin{bmatrix}
			\mathbf{v}(1) & \mathbf{v}(2)^\ast& \ldots &\mathbf{v}(L)^\ast \\
			\mathbf{v}(2) & \mathbf{v}(1) & \ldots & \mathbf{v}(L-1)^\ast \\
			\vdots      &  \vdots     & \ddots &  \vdots     \\
			\mathbf{v}(L) & \mathbf{v}(L-1) & \ldots & \mathbf{v}(1)
\end{bmatrix}.
\label{11}
\end{equation}
	
Second, the mask matrix $ \mathbf{G} \in \mathbb{C}^{L \times L}$ is defined based on the space-frequency difference constraints in the FDA. It serves to identify which elements in the covariance matrix can be replaced by  $\mathbf{v}(l)$ and which cannot. The elements $g_{i, j}$ of this matrix are given by
\begin{equation}
g_{i, j}=\begin{cases}	
		1, \quad (|d_i-d_j|,|f_i-f_j|)=(d_l-d_1,f_l-f_1),1\le l,i,j\le L,\\
		0, \quad \rm{otherwise.}
\end{cases}
\label{12}
\end{equation}
	
Finally, the reference covariance matrix can be expressed as
\begin{equation}
\tilde{\mathbf{R}}_{\rm{v}}=\mathbf{R}_{\rm{m}}\circ\mathbf{G}.
\label{13}
\end{equation}
	
\begin{figure}[h]
\centering
\includegraphics[width=0.8\linewidth]{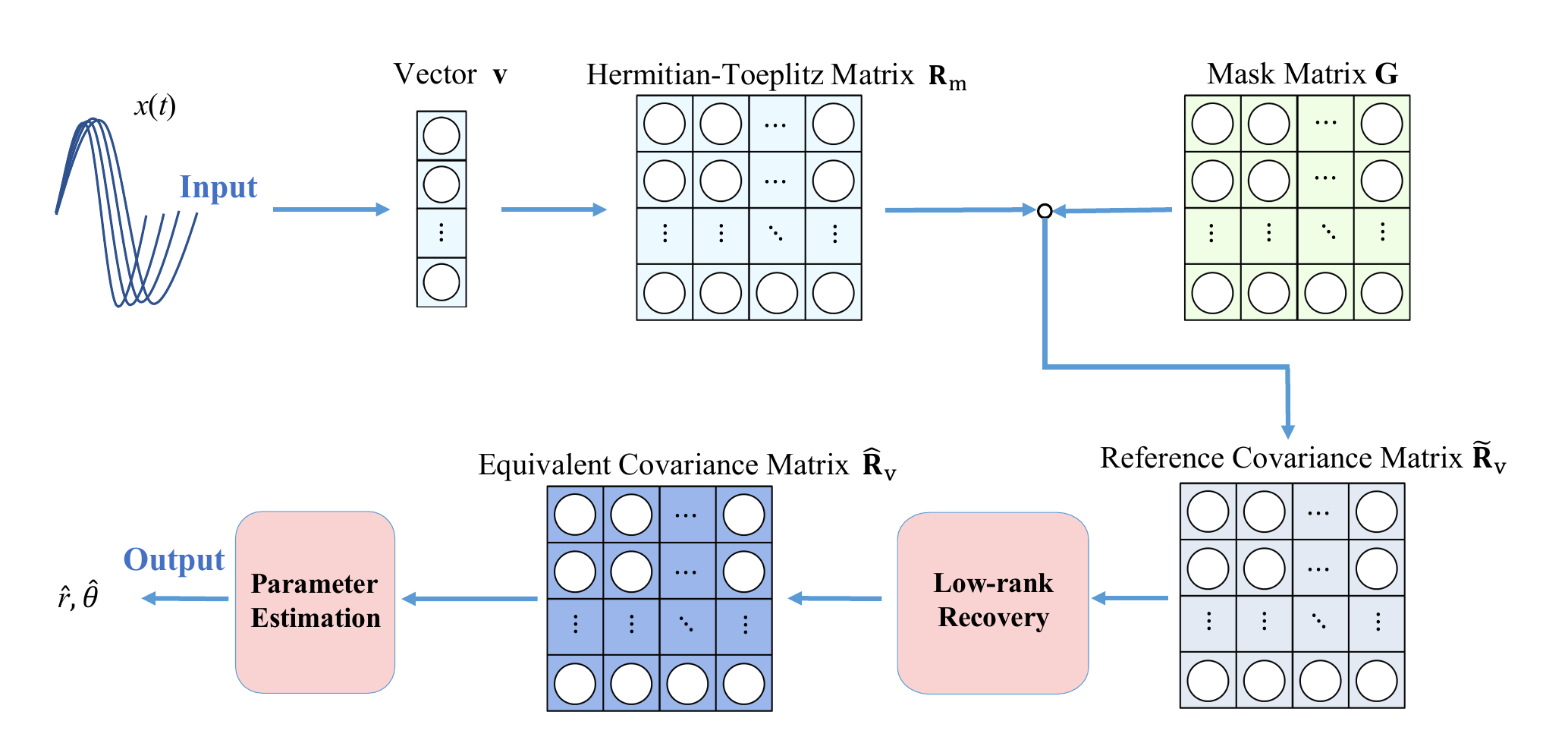}
\caption{Framework of signal processing flow for decoherence joint DoA-range estimation.}
\label{figs2}
\end{figure}

The reference covariance matrix will be utilized in the subsequent content to recover the equivalent covariance matrix. A flowchart of the proposed framework is depicted in Fig.~\ref{figs2}.

\subsection{Rank-recovery-based Coherent Source Localization}	
\label{3.2}

Since real-world covariance matrix $\mathbf{R}_{\rm{v}}$ generally exhibits low-rank property, this Hermitian matrix can be reconstructed via low-rank matrix reconstruction techniques such as NNM \cite{7539135}, ANM \cite{8472789}, and off-grid algorithms \cite{8474369}. However, when the phase differences of coherent sources reach specific values, both NNM and off-grid algorithms may suffer from performance degradation. In this work, we use ANM to reconstruct the equivalent covariance matrix.

Based on the atomic norm framework \cite{TANG2023109136}, an atom of ${\mathbf R}_{\mathrm v}$ is written as
\begin{equation}
\mathbf{B}(\theta,r)=\mathbf{u}(\theta,r)\mathbf{u}^{\mathsf{H}}(\theta,r),
\end{equation}
where $\mathbf{u}(\theta,r)=[1, \mathrm{e}^{-\jmath\frac{2\pi d\sin{\theta}}{\lambda}+\jmath\frac{4\pi (f_2-f_1) r}{\rm{c}}}, \ldots, \mathrm{e}^{-\jmath\frac{2\pi (L-1)d\sin\theta}{\lambda} + \jmath\frac{4\pi (f_L-f_1) r}{\rm{c}}}]^\mathsf{T}$. The corresponding atom set is then defined as
\begin{equation}
\begin{aligned}		\mathbb{A}_{\rm{r}}&=\left\{\mathbf{B}(\theta,r)\Big|\theta\in[-90^{\circ},90^{\circ}],r\in\left[0,\frac{c}{2\Delta f}\right]\right\}\\			&=\left\{\mathbf{u}(\theta,r)\mathbf{u}^{\mathsf{H}}(\theta,r)\Big|\theta\in[-90^{\circ},90^{\circ}],r\in\left[0,\frac{c}{2\Delta f}\right]\right\}.
\end{aligned}
\end{equation}
The atomic $\ell_0$-norm, defined as the minimum number of atoms required to reconstruct an equivalent covariance matrix $\mathbf {R}_{\rm{v}}$, can be formulated as
\begin{equation}
\Vert\mathbf{R}\Vert_{\mathbb{A},0}=\mathop{\rm{inf}}\limits_{K} \Bigg\{\mathbf{R}=\sum\limits_{k}p_k\mathbf{B}(\theta_k,r_k), p_k \geq 0 \Bigg\}.
\label{17}
\end{equation}
The reconstruction of $\mathbf{R}_{\mathrm{v}}$ is formulated as a sparse decomposition problem seeking the minimum number of atoms from the predefined atom set. The reconstruction problem is lossless, but the $\ell_0$ minimization problem \eqref{17} is NP-hard \cite{8108559}. To address this, we apply convex relaxation, which leads to the following $\ell_1$ minimization problem
\begin{equation}
	\label{133}
\Vert\mathbf{R}\Vert_{\mathbb{A}_{\rm{r}}}=\mathop{\rm{inf}} \Bigg\{\sum\limits_{k}p_k\Big|\mathbf{R}=\sum\limits_{k}p_k\mathbf{u}(\theta_k,r_k) \mathbf{u}^{\mathsf{H}}(\theta_k,r_k), p_k \geq 0 \Bigg\}.
\end{equation}
		
Taking the matrix $\tilde{\mathbf{R}}_{\rm{v}}$ in \eqref{13} as a reference, the ANM problem for reconstructing the Hermitian covariance matrix can be formulated as
\begin{equation}
\begin{aligned}
\min\limits_{\mathbf{R}\in \mathbb{C}^{L\times L}}\quad&{\Vert\mathbf{R}\Vert}_{\mathbb{A}_{\rm{r}}}\\
\rm{s.t.}\ \quad&\left\Vert\mathbf{R}\circ\mathbf{G}-{\tilde{\mathbf{R}}}_{\rm{v}}\right\Vert_{\rm{F}}^2\le\varepsilon,\\
				&\mathbf{R} \succeq 0,
\label{19}
\end{aligned}
\end{equation}
where $\varepsilon$ is a user-defined error threshold  for constraining the fitting error between $\mathbf{R}\circ\mathbf{G}$ and ${\tilde{\mathbf{R}}_{\rm{v}}}$. Alternatively, this problem can be reformulated as
\begin{equation}
\begin{aligned}
\min\limits_{\mathbf{R}\in \mathbb{C}^{L\times L}}\quad&\left\Vert\mathbf{R}\circ\mathbf{G}-{\tilde{\mathbf{R}}}_{\rm{v}}\right\Vert_{\rm{F}}^2+\gamma\left\Vert\mathbf{R}\right\Vert_{\mathbb{A}_{\rm{r}}}\\
\rm{s.t.}\ \quad
		&\mathbf{R} \succeq 0,
\end{aligned}
\end{equation}

where $\gamma$ is a regularization parameter. Moreover, the Hermitian matrix $\mathbf{R}$ can be decomposed as $
\mathbf{R}=\sum\limits_{k=1}^{\operatorname{rank}(\mathbf{R})}p_k \mathbf{u}(\theta_k,r_k) \mathbf{u}^{\mathsf{H}}(\theta_k,r_k),
$ where $\operatorname{rank}(\cdot)$  denotes the rank of a matrix. Therefore, we have $\operatorname{Tr}(\mathbf{R})= L\sum\limits_{k=1}^{\operatorname{rank}(\mathbf{R})}p_k$. By the definition of the atomic norm   $\Vert\mathbf{R}\Vert_{\mathbb{A}_{\rm{r}}}$ in \eqref{133}, the atomic norm  satisfies $\Vert\mathbf{R}\Vert_{\mathbb{A}_{\rm{r}}}=\operatorname{Tr}(\mathbf{R})/L$. Consequently, following the ANM framework established in  \cite{8472789}, the atomic-norm matrix can be calculated using semidefinite programming (SDP) as follows
\begin{equation}
\begin{aligned}
\min\limits_{\mathbf{R}\in \mathbb{C}^{L\times L}}\quad&\frac{1}{2}\left\Vert\mathbf{R}\circ\mathbf{G}-{\tilde{\mathbf{R}}}_{\rm{v}}\right\Vert_{\rm{F}}^2+\delta \mathop{\rm{Tr}}\left(\mathbf{R}\right)\\
		\rm{s.t.}\ \quad
	&\mathbf{R} \succeq 0,
\end{aligned}
\label{21}
\end{equation}
where $\delta = \gamma/L$. As a convex optimization problem \cite{4012317}, \eqref{21} can be solved using the CVX toolbox \cite{cvx}. Subsequently, the reconstructed equivalent covariance matrix
$\hat{\mathbf{R}}_{\rm{v}}$  enables 2D MUSIC for joint estimation of range and azimuth angle.  The spatial spectrum of 2D MUSIC is given by
\begin{equation} \left(\hat{\theta},\hat{r}\right)=\mathop{\rm{arg}}\max\limits_{\theta,r}{\frac{1}{\hat{\mathbf{a}}^{\mathsf{H}}(\theta,r)\mathbf{U}_{\rm{N}}\mathbf{U}_{\rm{N}}^{\mathsf{H}}\hat{\mathbf{a}}(\theta,r)}},
\label{22}
\end{equation}
where $\hat{\mathbf{a}}(\theta,r)=[1,\mathrm{e}^{-\jmath\frac{2\pi d\sin{\theta}}{\lambda}+\jmath\frac{4\pi (f_2-f_1) r}{\rm{c}}},\ldots, \mathrm{e}^{-\jmath\frac{2\pi (L-1)d\sin\theta}{\lambda}+\jmath\frac{4\pi (f_L-f_1) r}{\rm{c}}}]^\mathsf{T}$. $\mathbf{U}_{\rm{N}}$ denotes the noise subspace of $\hat{\mathbf{R}}_{\rm{v}}$. When the number of signal sources is known, $\mathbf{U}_{\rm{N}}$ is defined as the noise subspace of $\hat{\mathbf{R}}_{\rm{v}}$, formed by the eigenvectors corresponding to $L-K$ smallest eigenvalues of $\hat{\mathbf{R}}_{\rm{v}}$.  The joint DoA-range estimation can then be performed using Equation \eqref{22}. In addition, unlike spatial smoothing techniques which incur aperture reduction, the proposed method has no aperture loss. A summary of the proposed joint DoA-range estimation algorithm is provided in \textbf{Algorithm~\ref{Algorithm 1}}.  However, it employs the CVX toolbox to solve the SDP problem, which incurs prohibitively high computational complexity. Subsequently, we derive the alternating direction method of multipliers (ADMM) solver, achieving substantial computational complexity reduction.

\begin{algorithm}
\caption{Joint DoA-range estimation based on decoherent equivalent covariance matrix reconstruction.}
\begin{algorithmic}[1]
\Require Signal matrix of non-uniform FDA $\{\mathbf{x}(t)\}_{t=1}^T$
\Ensure DoA-range estimates of $K$ signal sources, i.e., $\{(\theta_k,r_k)\}_{k=1}^K$
\State Initialize regularization parameter $\delta$;
\State Extract the  vector $\mathbf{v}$ from the covariance matrix;
\State Construct the Hermitian-Toeplitz matrix $\mathbf{R}_{\rm{m}}$ according to \eqref{11};
\State Define the mask matrix $\mathbf{G}$  according to  \eqref{12};
\State Obtain the reference covariance matrix $\tilde{\mathbf{R}}_{\rm{v}}$ using \eqref{13};
\State  Reconstruct the equivalent covariance matrix by solving \eqref{21};
\State Compute spatial spectrum according to \eqref{22}.
\end{algorithmic}
\label{Algorithm 1}
\end{algorithm}

\subsection{ADMM Solver}	

The ADMM decomposes the global optimization problem into smaller local subproblems, iteratively updating their optimal solutions \cite{8812953}.  The original SDP problem in \eqref{21} can be rewritten as
\begin{equation}
	\begin{aligned}
		\min\limits_{\mathbf{R}\in \mathbb{C}^{L\times L}, \mathbf{U}\in \mathbb{C}^{L\times L}}\quad&\frac{1}{2}\left\Vert\mathbf{R}\circ\mathbf{G}-{\tilde{\mathbf{R}}}_{\rm{v}}\right\Vert_{\rm{F}}^2+\delta \mathop{\rm{Tr}}\left(\mathbf{U}\right)\\
		\rm{s.t.}\ \quad
		&\mathbf{U}=\mathbf{R},\;\mathbf{U}\succeq0.
	\end{aligned}
	\label{e24}
\end{equation}
The augmented Lagrangian function for optimization problem \eqref{e24} is formulated as
\begin{equation}
	\begin{aligned}
		\mathcal{L}(\mathbf{R},\mathbf{U},\mathbf{\Lambda})=&\frac{1}{2}\left\Vert\mathbf{R}\circ\mathbf{G}-{\tilde{\mathbf{R}}}_{\rm{v}}\right\Vert_{\rm{F}}^2+\delta \mathop{\rm{Tr}}\left(\mathbf{U}\right)+\langle\mathbf{\Lambda},\mathbf{U}-\mathbf{R}\rangle+\frac{\rho}{2}\left\Vert\mathbf{U}-\mathbf{R}\right\Vert_{\rm{F}}^2
	\end{aligned},
	\label{e25}
\end{equation}
where $\mathbf{\Lambda}$ is the augmented Lagrangian parameter, $\langle  \cdot, \cdot \rangle$ denotes inner product, and $\rho$ is a regularization parameter. From the
 Lagrangian formulation, the closed-form solutions at iteration $n_{\mathrm{iter}}$ are
derived as

\begin{subequations}
	\begin{align}
	\mathbf{R}^{(n_{\mathrm{iter}}+1)}&=\left[-\mathbf{G}\circ\tilde{\mathbf{R}}_{\rm{v}}-\rho\left(\mathbf{U}^{(n_{\mathrm{iter}})}+\rho^{-1}\mathbf{\Lambda}^{(n_{\mathrm{iter}})}\right)\right]\circ(-\rho\mathbf{J}-\mathbf{G})^-,	\label{e331}\\
		\mathbf{\Lambda}^{(n_{\mathrm{iter}}+1)}&=\mathbf{\Lambda}^{(n_{\mathrm{iter}})}+\rho\left(\mathbf{U}^{( n_{\mathrm{iter}}+1)}-\mathbf{R}^{(n_{\mathrm{iter}}+1)}\right),	\label{e332}\\
			\mathbf{U}^{(n_{\mathrm{iter}}+1)}&=\mathbf{E}^{(n_{\mathrm{iter}})}\mathbf{\Sigma}_+^{(n_{\mathrm{iter}})}\mathbf{E}^{(n_{\mathrm{iter}}){\mathsf{H}} },	\label{e3313}
	\end{align}
\end{subequations}
where $(\cdot)^{(n_{\mathrm{iter}})}$ represents  the value of a variable updated in the $n_{\mathrm{iter}}$-th iteration, $((-\rho\mathbf{J}-\mathbf{G})^-)_{i,j}=\frac{1}{((-\rho\mathbf{J}-\mathbf{G}))_{i,j}}$, and $\mathbf{\Sigma}_+^{(n_{\mathrm{iter}})}$ is derived by setting all the negative eigenvalues of   $\mathbf{\Sigma}^{(n_{\mathrm{iter}})}$ to zero. Each subproblem within the ADMM framework admits closed-form solutions that are computed iteratively until convergence. Derivations of these solutions are provided in the Appendix, while the complete procedure outlined in \textbf{Algorithm~\ref{Algorithm 2}}.
\renewcommand{\algorithmicrequire}{\textbf{Input:}}
\renewcommand{\algorithmicensure}{\textbf{Output:}}
\begin{algorithm}
	\caption{Efficient ADMM solver for joint DoA-range estimation of coherent sources.}
	\begin{algorithmic}[1]
		\Require Signal matrix of non-uniform FDA $\{\mathbf{x}(t)\}_{t=1}^T$
		\Ensure DoA-range estimates of $K$ signal sources, i.e., $\{(\theta_k,r_k)\}_{k=1}^K$
		\State Initialize $\mathbf{U}$, $\mathbf{\Lambda}$ , $\rho$, $\delta$;
		\State Extract the  vector $\mathbf{v}$ from the covariance matrix;
		\State Construct the Hermitian-Toeplitz matrix $\mathbf{R}_{\rm{m}}$ according to \eqref{11};
		\State Define the mask matrix $\mathbf{G}$  according to  \eqref{12};
		\State Obtain the reference covariance matrix $\tilde{\mathbf{R}}_{\rm{v}}$ using \eqref{13};
		   \For {$n_{\mathrm{iter}}=1$ to $N^{\rm{iter}}_{\rm{max}}$}
		\State Optimize	$\mathbf{R}^{(n_{\mathrm{iter}})}$ using \eqref{e331};
		\State Optimize	 $\mathbf{\Lambda}^{(n_{\mathrm{iter}})}$  using \eqref{e332};
		\State Optimize	 $\mathbf{U}^{(n_{\mathrm{iter}})}$  using \eqref{e3313};
		\If{$\left\Vert\mathbf{R}^{(n_{\mathrm{iter}})}-\mathbf{R}^{(n_{\mathrm{iter}}-1)}\right\Vert_{\rm{F}}^2\leq10^{-5}$}
		\State Break;
		\EndIf
		\EndFor
		\State Compute spatial spectrum according to \eqref{22}.
	\end{algorithmic}
	\label{Algorithm 2}
\end{algorithm}

\section{Performance Analysis}	
\label{s6}

In this section, we analyze the computational complexity and reconstruction performance  of the proposed joint estimation scheme, thereby validating its efficacy in localization of coherent signal sources.

\subsection{Computational Complexity}	

The computational complexity of the proposed algorithm, as outlined in \textbf{Algorithm~\ref{Algorithm 1}}, is primarily determined by Steps $6$ and $7$.  Solving for the $L$-dimensional matrix $\hat{\mathbf{R}}_{\rm{v}}$ via interior-point methods \cite{11111} incures a complexity of $\mathcal{O}((L^2)^{3.5})$. The computational complexity of calculating the 2D MUSIC spectrum using \eqref{22} is $\mathcal{O}(mn(L + L(L-K)))$, where $n$ and $m$ represent the range and angle search intervals, respectively. Thus, the overall complexity of  \textbf{Algorithm~\ref{Algorithm 1}} is $\mathcal{O}((L^2)^{3.5}+mnL^2)$.  \textbf{Algorithm \ref{Algorithm 2}} reduces computational
burden by replacing SDP with iterative updates in Steps $6$-$13$, achieving a complexity of $\mathcal{O}(N_{\rm{iter}}L^2)$, where $N_{\rm{iter}}$ denotes  iteration count. Therefore, the overall complexity of  \textbf{Algorithm \ref{Algorithm 2}} is $\mathcal{O}(N_{\mathrm{iter}}L^2 +mnL^2)$.
In comparison, the coherent robust digital beamforming (DBF) algorithm has a complexity of $\mathcal{O}(mnLT)$, the ML-AP algorithm \cite{CHOI2024109434} has a complexity of $\mathcal{O}(mnK(N_{\rm{iter}} + 1)L^2)$, and the compressed sensing (CS) algorithm \cite{CAI201859} has a complexity of $\mathcal{O}((mn)^{3.5})$.

\subsection{Selection of Regularization Parameter}	
 In this subsection, we examine the determination  of the regularization parameter $\delta$ in Equation \eqref{21}, which is determined using the lower bound criterion established in \cite{article}.

\textit{Lemma} $\mathit{1}$: Let $\{\mathbf{x}(t),t =1, 2, \ldots , T\}$ as a set of zero mean .i.d. Gaussian random vectors, each following a distribution of $\mathcal{CN}(0,\mathbf{R}_{\mathrm{x}})$.
Then,
\begin{equation}
	\mathbb{P}\left\{\left\Vert\mathbf{R}_{\rm{x}}-\hat{\mathbf{R}}_{\rm{x}} \right\Vert_{\rm{F}}\geq\frac{\rm{Tr(\mathbf{R}_{\rm{x}})}}{\sqrt T}\right\}\leq 2\rm{e}^{-2c_1\sqrt {\mathit{T}}},
	\label{35}
\end{equation}
where $\mathbb{P}\{\cdot\}$ denotes the probability, $\rm{c}_1$ is a positive constant, $\mathbf{R}_{\rm{x}} $ is the ideal covariance matrix of $\mathbf{x}(t)$, and $\hat{\mathbf{R}}_{\rm{x}} $ is the estimated covariance matrix of $\mathbf{x}(t)$.

The relational principle derived in \eqref{35} can be generalized to  $\left\Vert\overline{\mathbf{R}}_{\rm{v}}\circ\mathbf{G}-{\tilde{\mathbf{R}}_{\rm{v}}}\right\Vert_{\rm{F}}$, we have
\begin{equation}
	\mathbb{P}\left\{\left\Vert\overline{\mathbf{R}}_{\rm{v}}\circ\mathbf{G}-{\tilde{\mathbf{R}}_{\rm{v}}}\right\Vert_{\rm{F}}\leq\frac{\rm{Tr(\overline{\mathbf{R}}_{\rm{v}}\circ\mathbf{G})}}{\sqrt T}\right\}\geq 1-2\rm{e}^{-2c_1\sqrt {\mathit{T}}},
	\label{36}
\end{equation}
where $\overline{\mathbf{R}}_{\rm{v}}=\mathbf{R}_{\rm{v}}+\sigma_{\rm{n}}^2\mathbf{I}$ is the theoretical  equivalent covariance matrix. Without losing generality, the choice of regularization parameter $\delta$ can be  associated with the discrepancy in fitting between the theoretical reference covariance matrix $\overline{\mathbf{R}}_{\rm{v}}\circ\mathbf{G}$  and its practical counterpart $\tilde{\mathbf{R}}_{\rm{v}}$, as follows
\begin{equation}
	\delta\geq\frac{\rm{Tr(\overline{\mathbf{R}}_{\rm{v}}\circ\mathbf{G})}}{\sqrt T}=\frac{\rm{Tr(\overline{\mathbf{R}}_{\rm{v}})}}{\sqrt T},
	\label{37}
\end{equation}
where the equation $\rm{Tr(\overline{\mathbf{R}}_{\rm{v}}\circ\mathbf{G})}=\rm{Tr(\overline{\mathbf{R}}_{\rm{v}})}$ holds because  the zero values of the mask matrix $\mathbf{G}$ is not on the diagonal.

\subsection{Equivalent Covariance Matrix Reconstruction Performance}	
	
In this subsection, we evaluate the performance of the low-rank matrix recovery problem described in \eqref{21}. A bound on the reconstruction error is derived to illustrate the efficacy of the proposed algorithm.

\textit{Theorem 1:} For the regularization parameter satisfying $\delta\geq\frac{\rm{Tr(\overline{\mathbf{R}}_{\rm{v}}\circ\mathbf{G})}}{\sqrt T}$, the reconstruction performance of Equation \eqref{21} is guaranteed by the following bound:
\begin{equation}
\begin{aligned}				\left\Vert\hat{\mathbf{R}}_{\rm{v}}\circ\mathbf{G}-\overline{\mathbf{R}}_{\rm{v}}\circ\mathbf{G}\right\Vert_{\rm{F}}\leq \delta+\sqrt{\delta^2+2\delta\rm{Tr}(\overline{\mathbf{R}}_{\rm{v}})},
\end{aligned}
\end{equation}
with probability at least $1-2{\mathrm e}^{-2c_1\sqrt T}$. The complete mathematical derivation of this theorem is provided in the Appendix.

		Optimal estimation accuracy is achieved when  the regularization parameter $\delta$ is set to  $\frac{\rm{Tr(\overline{\mathbf{R}}_{\rm{v}})}}{\sqrt T}$, the reconstruction performance of \eqref{21}, follows
		\begin{equation}
			\begin{aligned}	
				\left\Vert\hat{\mathbf{R}}_{\rm{v}}\circ\mathbf{G}-\overline{\mathbf{R}}_{\rm{v}}\circ\mathbf{G}\right\Vert_{\rm{F}}\leq \frac{1+\sqrt{1+2\sqrt{T}}}{\sqrt{T}}\rm{Tr}(\overline{\mathbf{R}}_{\rm{v}}).
			\end{aligned}
		\end{equation}

		Consequently, the reconstruction performance associated with Equation \eqref{21} is correlated with both the trace of the $\overline{\mathbf{R}}_{\rm{v}}$ and the number of snapshots.  	In addition, the  recovered part is $\hat{\mathbf{R}}_{\rm{v}}-\hat{\mathbf{R}}_{\rm{v}}\circ\mathbf{G}$.  The reconstruction performance between $\hat{\mathbf{R}}_{\rm{v}}$ and $\overline{\mathbf{R}}_{\rm{v}}$ follows
		\begin{equation}
			\begin{aligned}	
				\left\Vert\hat{\mathbf{R}}_{\rm{v}}-\overline{\mathbf{R}}_{\rm{v}}\right\Vert_{\rm{F}}\geq	\left\Vert\hat{\mathbf{R}}_{\rm{v}}\circ\mathbf{G}-\overline{\mathbf{R}}_{\rm{v}}\circ\mathbf{G}\right\Vert_{\rm{F}}
			\end{aligned},
			\label{45}
		\end{equation}
		where the equivalence is established if and only if the recovered portion $\hat{\mathbf{R}}_{\rm{v}}-\hat{\mathbf{R}}_{\rm{v}}\circ\mathbf{G}$ is in full agreement with its corresponding theoretical form $\overline{\mathbf{R}}_{\rm{v}}-\overline{\mathbf{R}}_{\rm{v}}\circ\mathbf{G}$. Moreover, the deviation term  $	\left\Vert\hat{\mathbf{R}}_{\rm{v}}-\overline{\mathbf{R}}_{\rm{v}}\right\Vert_{\rm{F}}$ in \eqref{45} can be further elaborated as
		\begin{equation}
			\begin{aligned}	
				\left\Vert\hat{\mathbf{R}}_{\rm{v}}-\overline{\mathbf{R}}_{\rm{v}}\right\Vert_{\rm{F}}&= \left\Vert\hat{\mathbf{R}}_{\rm{v}}-\hat{\mathbf{R}}_{\rm{v}}\circ\mathbf{G}+\hat{\mathbf{R}}_{\rm{v}}\circ\mathbf{G}-(\overline{\mathbf{R}}_{\rm{v}}-\overline{\mathbf{R}}_{\rm{v}}\circ\mathbf{G})-\overline{\mathbf{R}}_{\rm{v}}\circ\mathbf{G}\right\Vert_{\rm{F}}
				\\&\leq
				\left\Vert\hat{\mathbf{R}}_{\rm{v}}\circ\mathbf{G}-\overline{\mathbf{R}}_{\rm{v}}\circ\mathbf{G}\right\Vert_{\rm{F}}+\left\Vert\hat{\mathbf{R}}_{\rm{v}}-\hat{\mathbf{R}}_{\rm{v}}\circ\mathbf{G}-(\overline{\mathbf{R}}_{\rm{v}}-\overline{\mathbf{R}}_{\rm{v}}\circ\mathbf{G}) \right\Vert_{\rm{F}}
				\\&\leq
				\delta+\sqrt{\delta^2+2\delta\rm{Tr}(\overline{\mathbf{R}}_{\rm{v}})}+\left\Vert\hat{\mathbf{R}}_{\rm{v}}-\hat{\mathbf{R}}_{\rm{v}}\circ\mathbf{G}-(\overline{\mathbf{R}}_{\rm{v}}-\overline{\mathbf{R}}_{\rm{v}}\circ\mathbf{G}) \right\Vert_{\rm{F}}.
			\end{aligned}
		\end{equation}
		
Since the mask matrix $\mathbf{G}$ is determined by the space-frequency difference constraints of the non-uniform FDA, both $\hat{\mathbf{R}}_{\rm{v}}-\hat{\mathbf{R}}_{\rm{v}}\circ\mathbf{G}$ and $\overline{\mathbf{R}}_{\rm{v}}-\overline{\mathbf{R}}_{\rm{v}}\circ\mathbf{G}$ are deterministic given a systematic non-uniform FDA configuration. Simultaneously, the numerical verification of the reconstruction accuracy of the matrix $\hat{\mathbf{R}}_{\rm{v}}$ will be conducted within the framework of the simulation, and the results of this simulation will serve as the basis for validating the aforementioned accuracy.

\section{Simulations Results}
\label{s4}
		
In this section, we illustrate the advantages of the proposed scheme through numerical simulations.\footnote{{Source code is available at https://github.com/sh-liu/ERRB.git}} The FDA is assumed to operate in the X-band with a carrier frequency of $f_0=10\;\rm{GHz}$ and a unit frequency offset $\Delta f= 150\;\rm{KHz}$. A non-uniform FDA with $L=8$ sensors is considered. Specifically, the non-uniform FDA under simulation consists of $8$ physical sensors located at $\{0d, 1d, 2d, 3d, 4d, 5d, 6d, 7d\}$, with frequency increments set as $\{0\Delta  f, 1\Delta f, 3\Delta f, 4\Delta f, 6\Delta f, 7\Delta f, 9\Delta f, 10\Delta f\}$.  The input signal-to-noise ratio (SNR) of the $p$-th source is defined as $\rm{SNR}=10\log_{10}(\sigma_p^2/\sigma_n^2)$. In the subsequent simulations, $K$ far-field narrowband correlated sources with equal power  are considered. The $k$-th source is assumed to be located at $(\theta_k, r_k)$, where $\theta_k \in [-90^\circ, 90^\circ]$ and $r_k \in \left[0, \frac{\mathrm{c}}{2\Delta f}\right]$. Moreover, the number of Monte Carlo trials is set to $Z = 800$ and the number of ADMM-based algorithm iterations is set to $N_{\rm{iter}} = 1000$.

\subsection{2D Spatial Spectrum}

\begin{figure}[hp]
\centering
\subfloat[]{\includegraphics[width=0.33\linewidth]{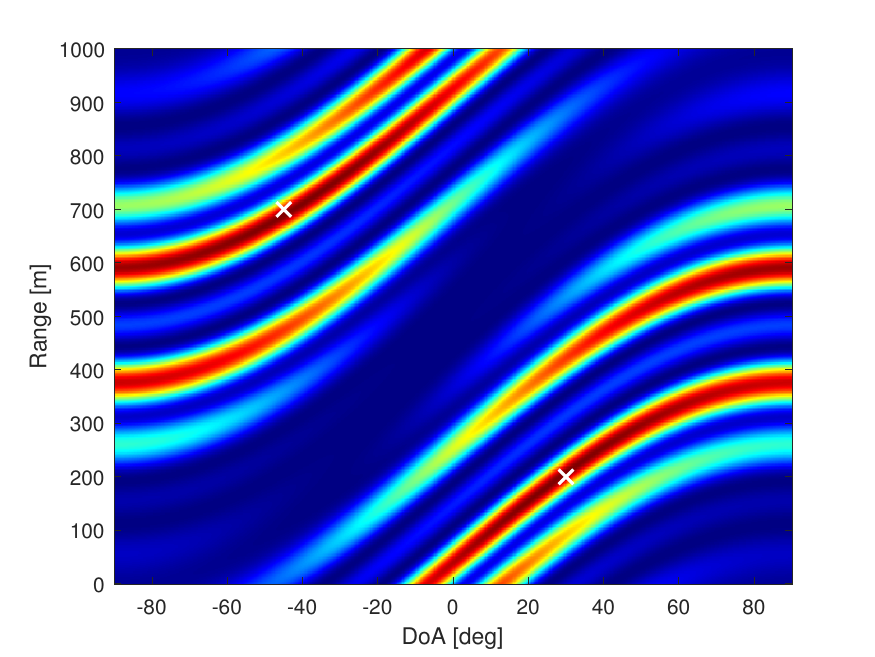}}\hfill
\subfloat[]{\includegraphics[width=0.33\linewidth]{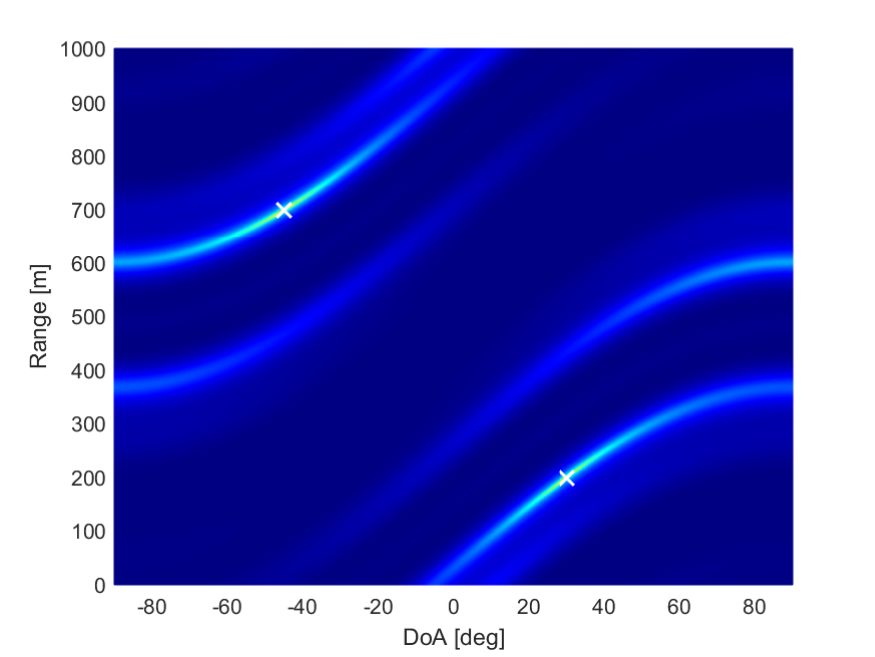}}\hfill
\subfloat[]{\includegraphics[width=0.33\linewidth]{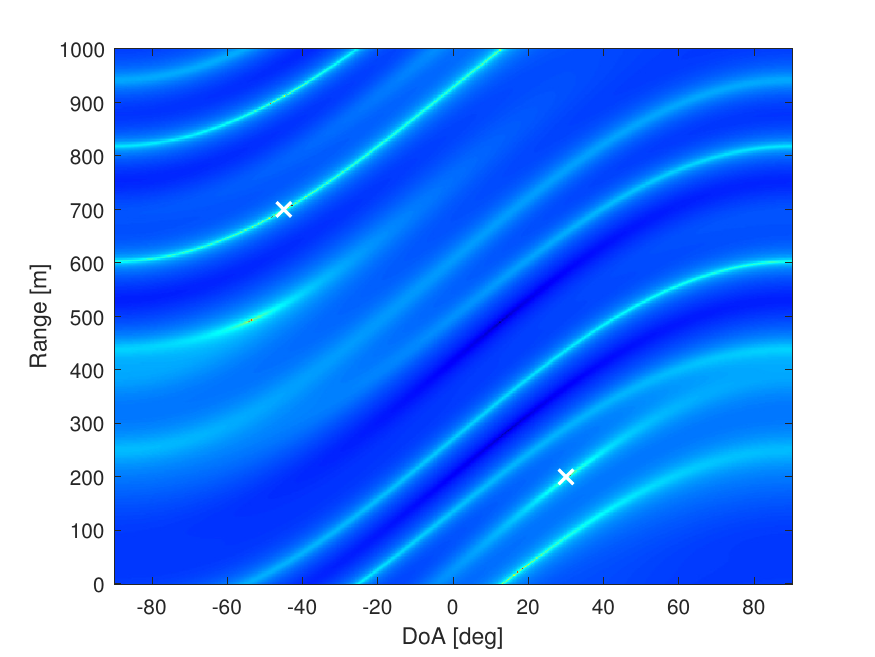}}\\\vspace{-1em}
\subfloat[]{\includegraphics[width=0.33\linewidth]{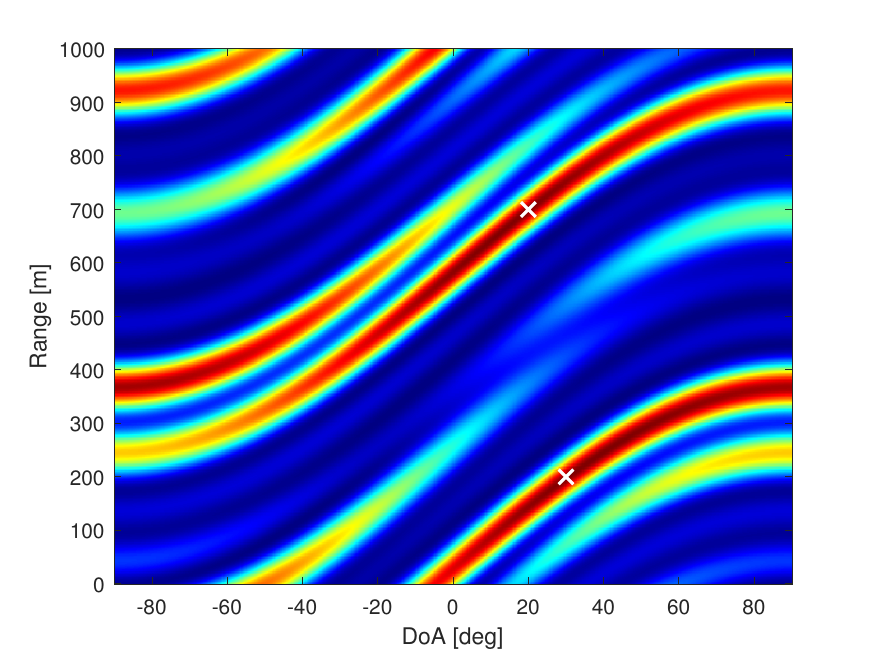}}\hfill
\subfloat[]{\includegraphics[width=0.33\linewidth]{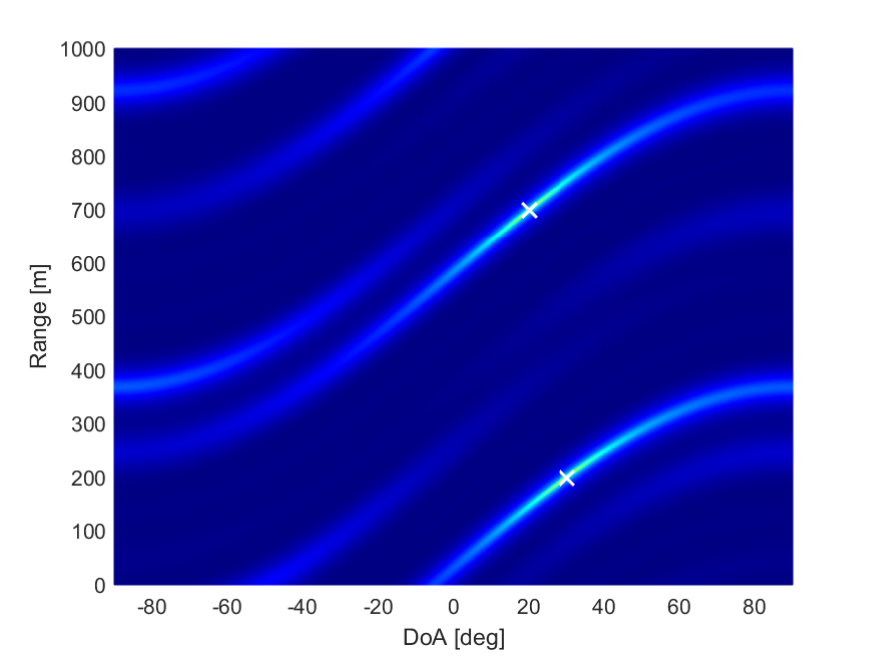}}\hfill
\subfloat[]{\includegraphics[width=0.33\linewidth]{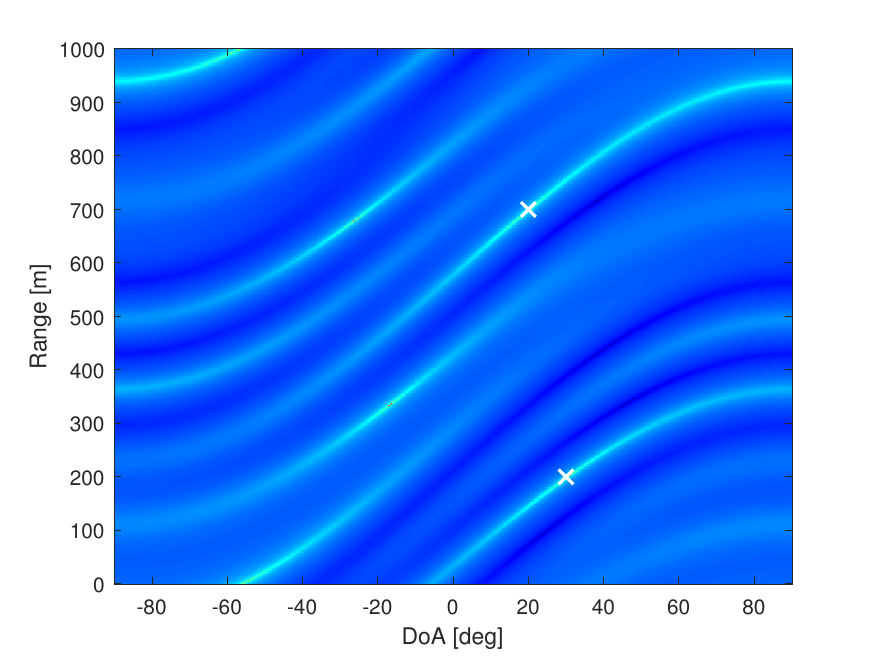}}\\\vspace{-1em}
\subfloat[]{\includegraphics[width=0.33\linewidth]{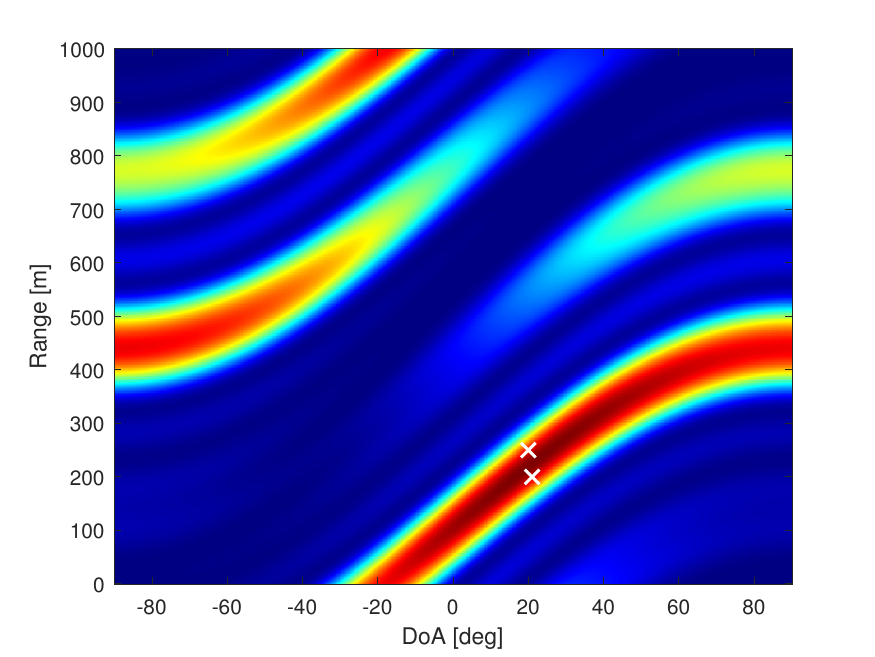}}\hfill
\subfloat[]{\includegraphics[width=0.33\linewidth]{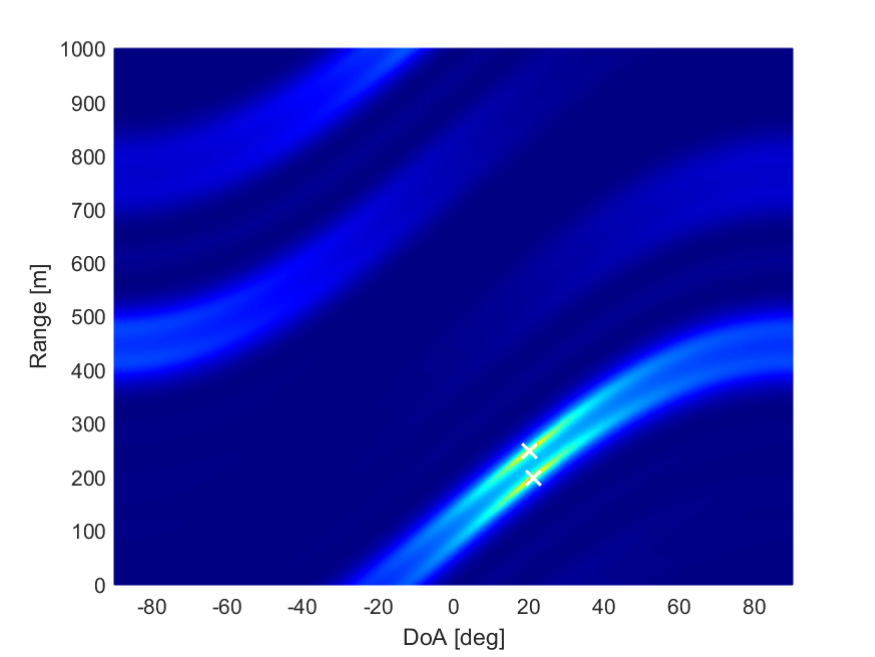}}\hfill
\subfloat[]{\includegraphics[width=0.33\linewidth]{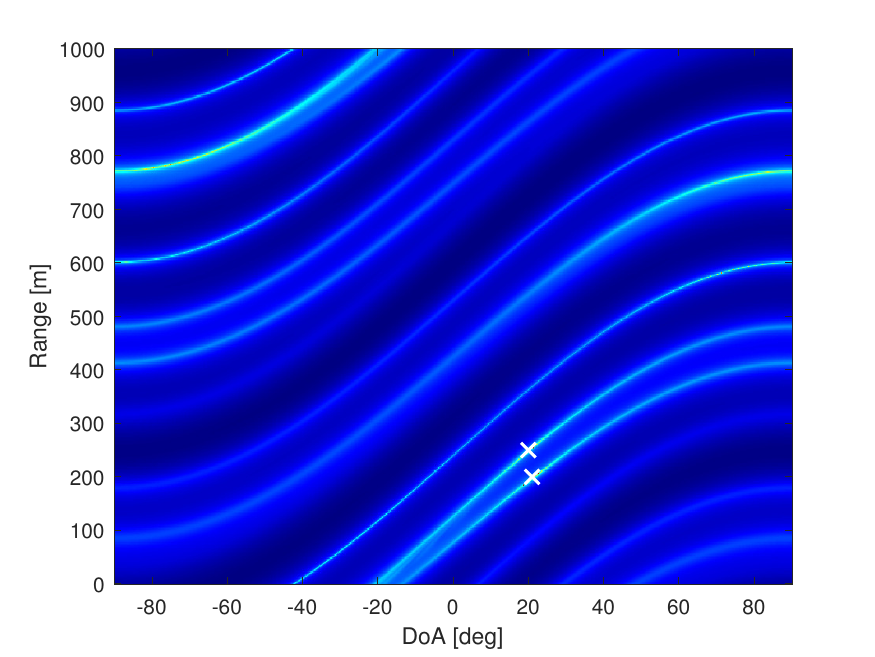}}\\\vspace{-.5em}
\caption{Joint DoA and range estimation of two  coherent sources with SNR=20 dB. (a) (d) (g) DBF. (b) (e) (h) the proposed method. (c) (f) (i) CS.  The white '$\times$' represent the true location.}
\label{fig1}
\end{figure}

In this example, we consider two coherent sources with an SNR of $20\;\rm{dB}$ and the number of snapshots $T = 500$. The two sources are located at $(-45^\circ,700\;\rm{m})$ and $(30^\circ,200\;\rm{m})$, respectively. Since subspace-based super-resolution algorithms fail in the presence of coherent signals, we introduce the coherence-robust DBF algorithm and CS algorithm as comparative methods. As shown in Figs.~\ref{fig1} (a), (b), and (c), the CS, DBF, and proposed algorithms can achieve high-precision localization of the two coherent sources in the 2D spatial spectrum.

Next, we consider two fairly close coherent sources located at $(20^\circ, 700\;\rm{m})$ and $(30^\circ, 200\;\rm{m})$, respectively. As shown in Figs.~\ref{fig1} (d), (e), and (f), the DBF algorithm fails to achieve high-precision localization of the two coherent sources, while the CS algorithm generates multiple additional peaks. In contrast, the proposed algorithm can achieve high-precision localization of the two coherent sources.

\begin{figure}[hp]
\centering
\subfloat[]{\includegraphics[width=0.33\linewidth]{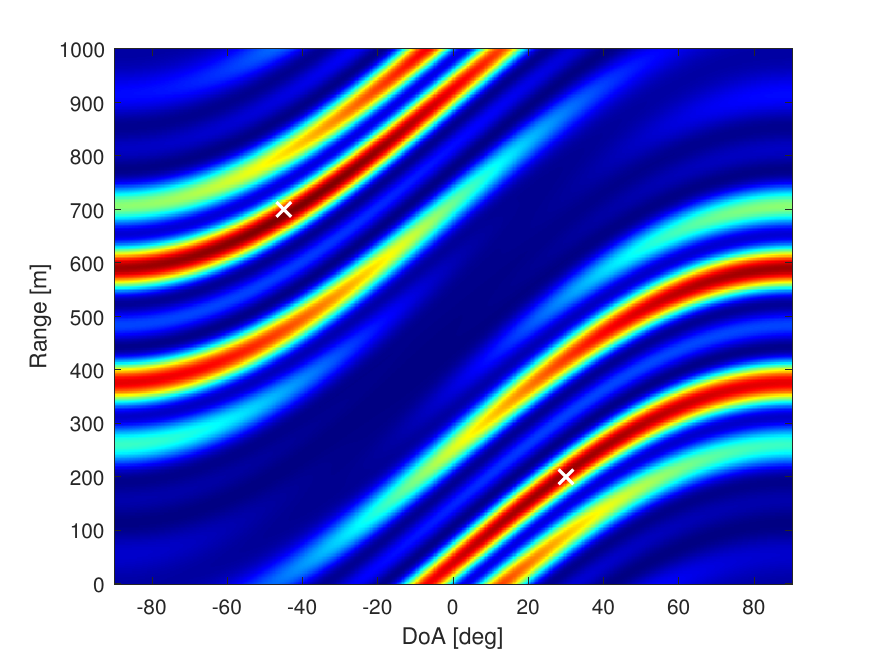}}\hfill
\subfloat[]{\includegraphics[width=0.33\linewidth]{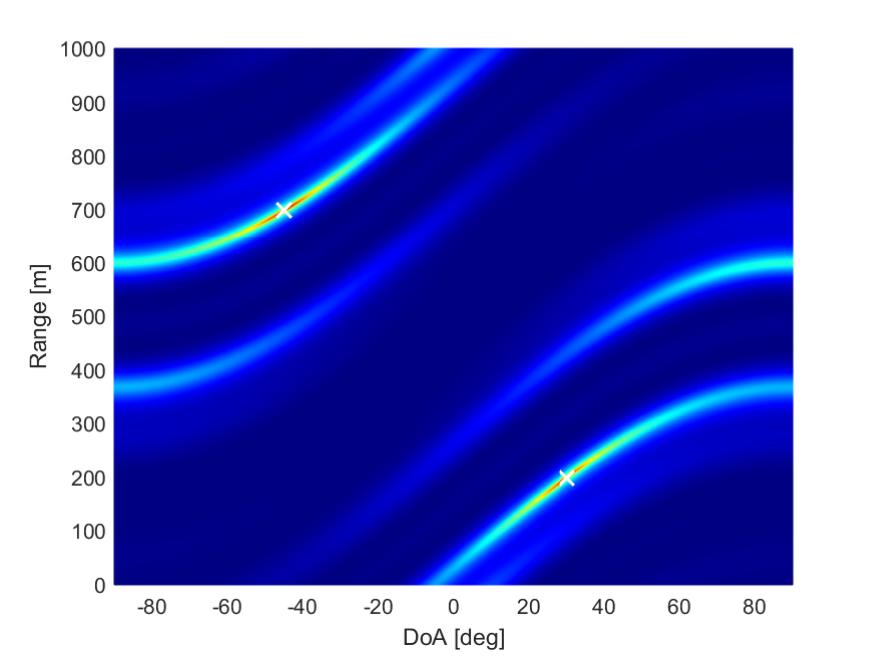}}\hfill
\subfloat[]{\includegraphics[width=0.33\linewidth]{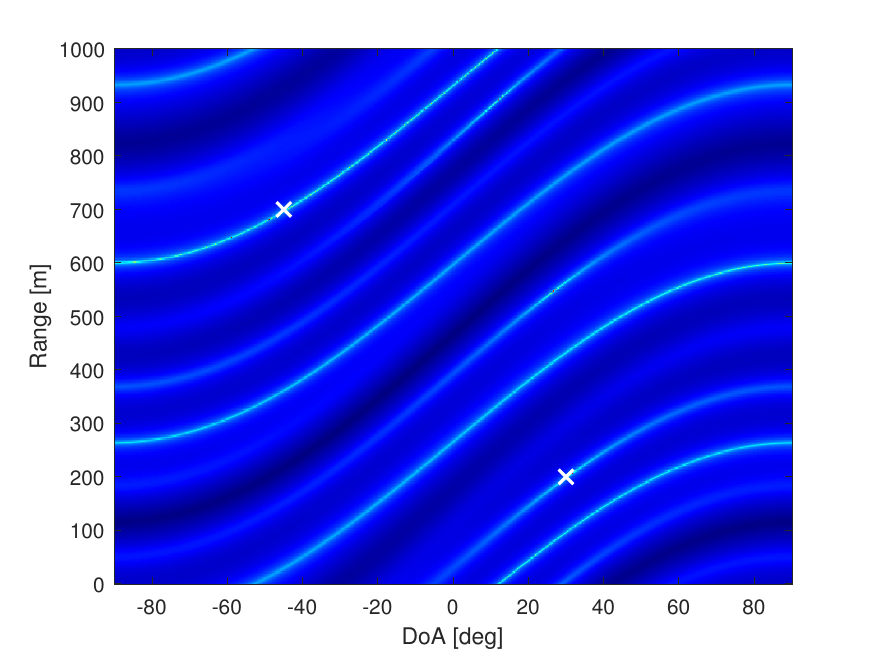}}\\\vspace{-1em}
\subfloat[]{\includegraphics[width=0.33\linewidth]{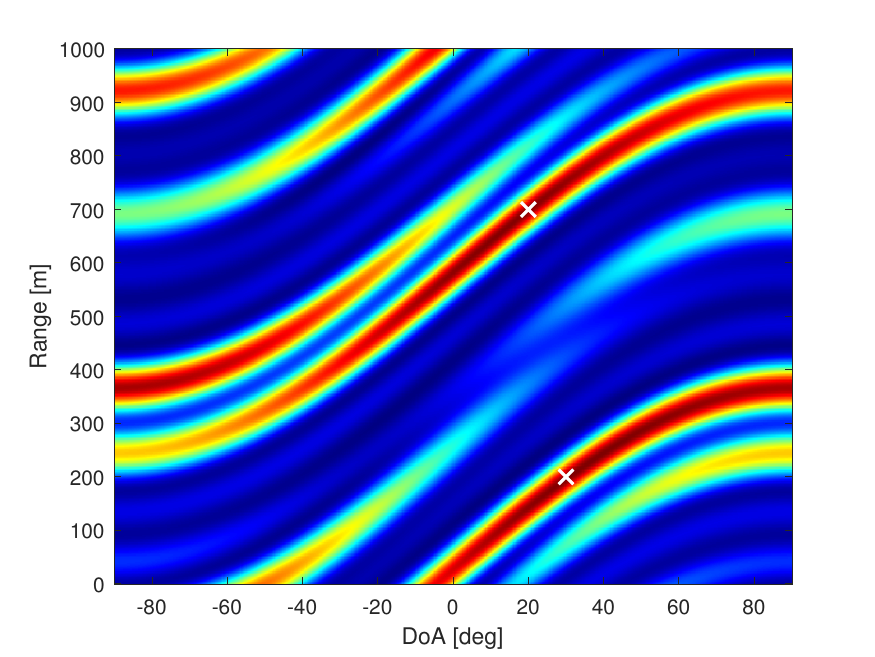}}\hfill
\subfloat[]{\includegraphics[width=0.33\linewidth]{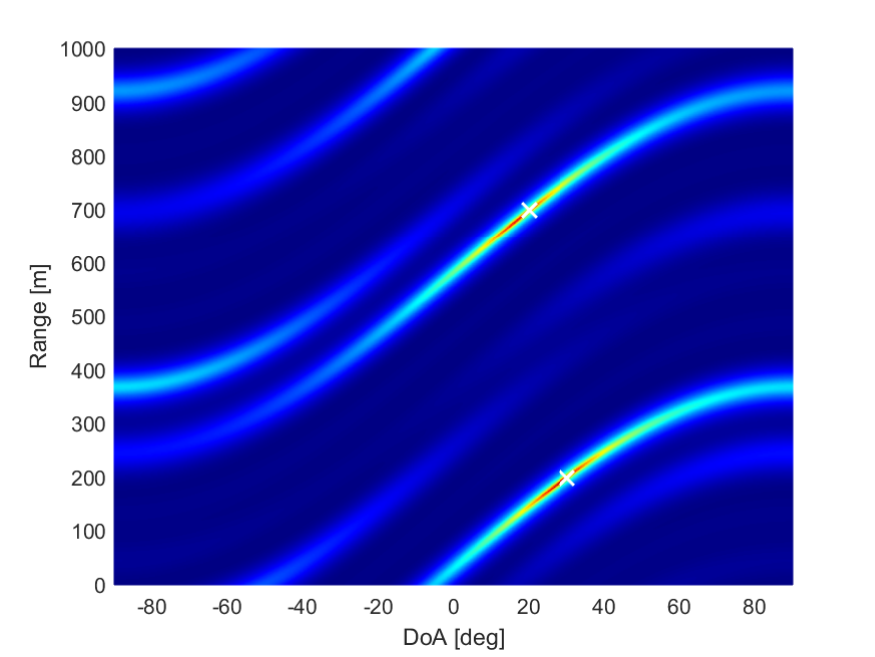}}\hfill	
\subfloat[]{\includegraphics[width=0.33\linewidth]{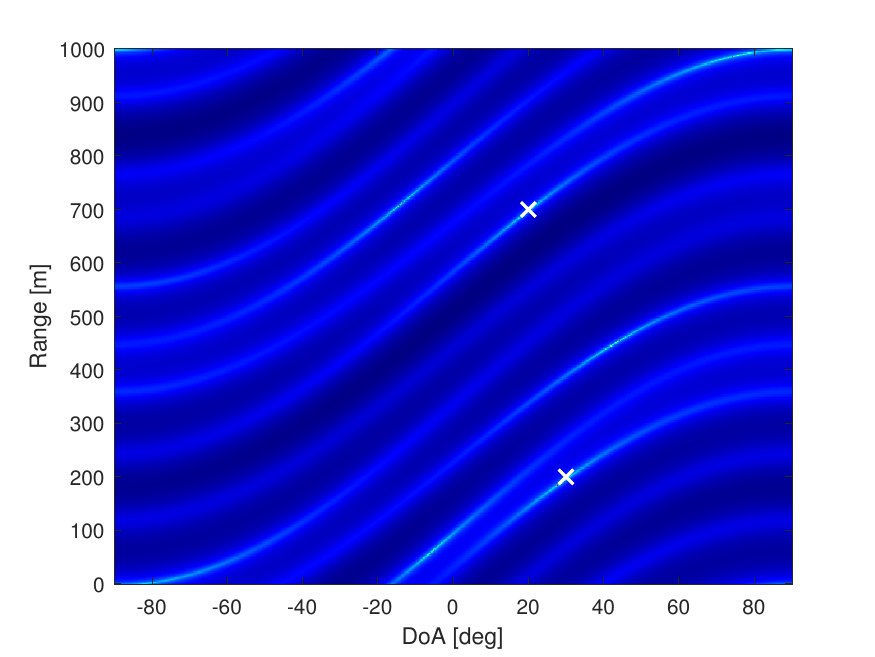}}\\\vspace{-1em}
\subfloat[]{\includegraphics[width=0.33\linewidth]{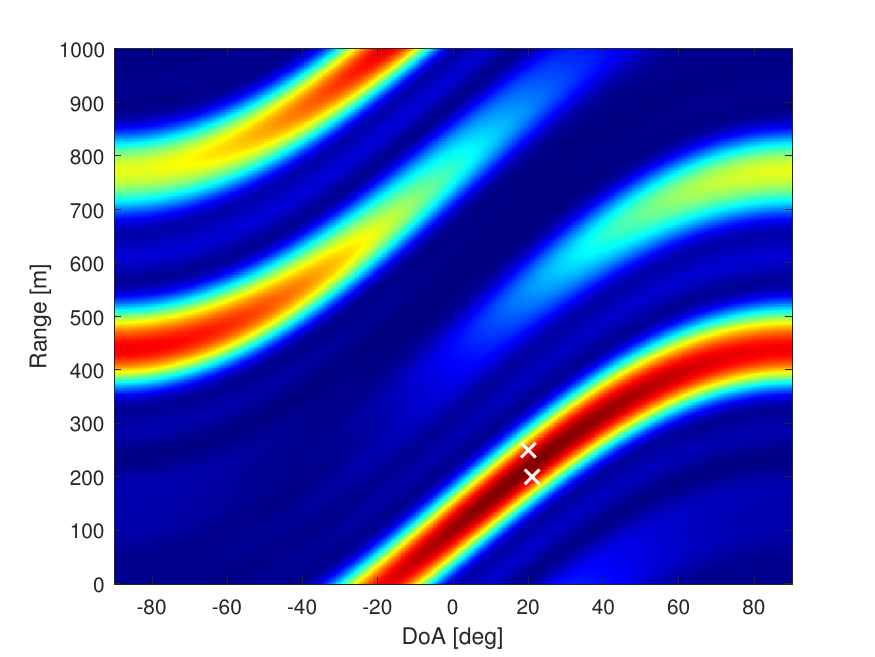}}\hfill
\subfloat[]{\includegraphics[width=0.33\linewidth]{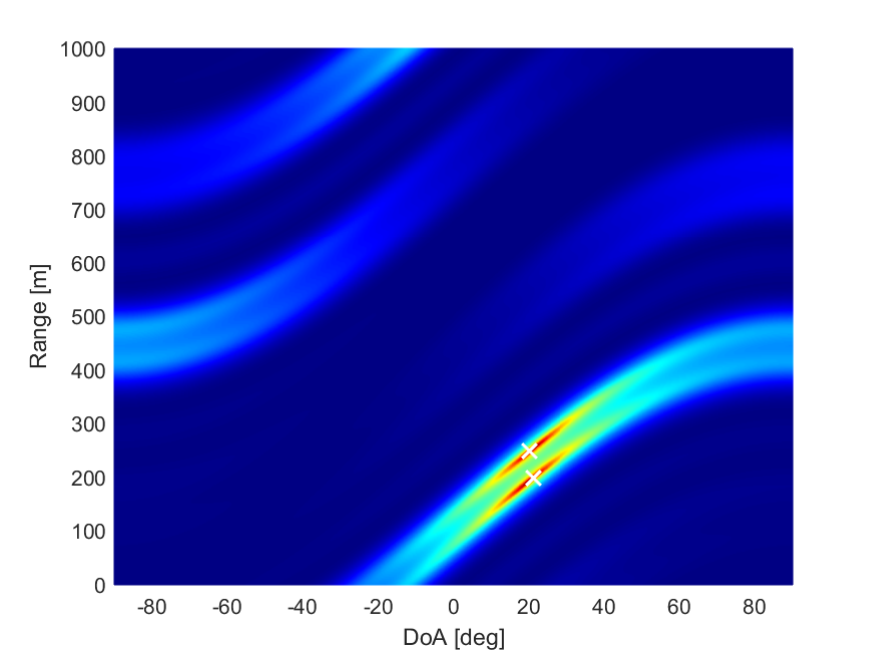}}\hfill
\subfloat[]{\includegraphics[width=0.33\linewidth]{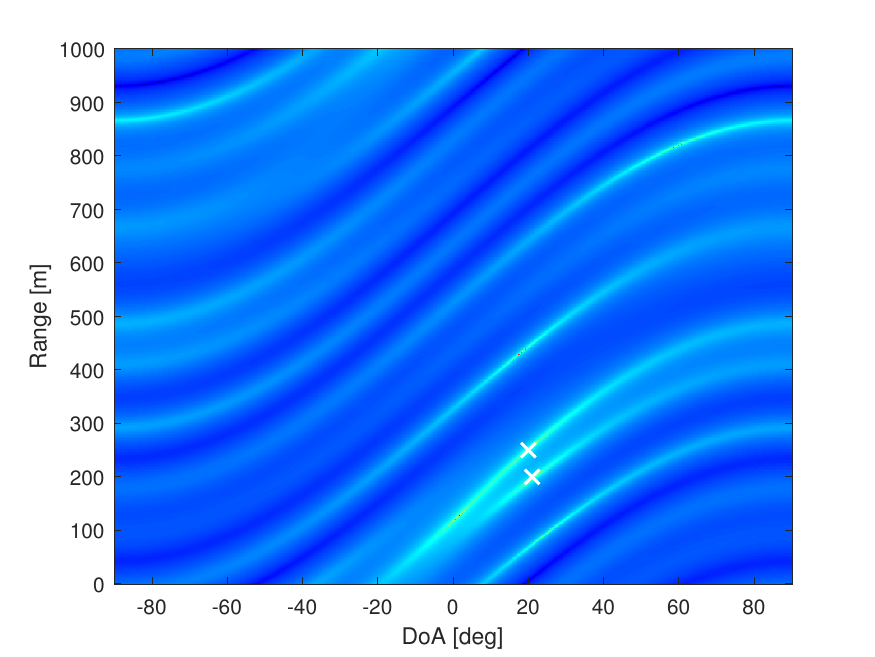}}\\\vspace{-.5em}
\caption{Joint DoA and range estimation of two  coherent sources with SNR=0 dB. (a) (d) (g) DBF. (b) (e) (h) the proposed method. (c) (f) (i) CS. The white '$\times$' represent the true location.}
\label{fig3}
\end{figure}

When two coherent targets are located at $(21^\circ, 200\;\rm{m})$ and $(20^\circ, 250\;\rm{m})$, respectively. Figs.~\ref{fig1} (g), (h), and (i) show that the DBF algorithm is completely ineffective. The CS algorithm also generates multiple additional peaks, whereas the proposed scheme successfully resolves both peaks in the actual source directions, demonstrating the effectiveness of the proposed algorithm in mitigating coherence. Additionally, we can observe from Fig.~\ref{fig1} that, the proposed algorithm exhibits smaller side lobes compared to the DBF algorithm, as it leverages the  inherent orthogonality between the signal and noise spaces.

When the SNR decreases to $0\;\rm{dB}$, as shown in Fig.~\ref{fig3}, all tested algorithms experience performance degradation due to the lower SNR. As can be seen from Fig. \ref{fig3}, the proposed algorithm's 2D spatial spectrum estimates achieve lower focusing precision than those in Fig. \ref{fig1} which were obtained at an SNR of $20\;\rm{dB}$. Moreover, the observed slight deviations between the joint DoA-range estimates and actual source positions originate from the  proposed algorithm's reconstruction process of the equivalent covariance matrix, which is successively derived from the reference covariance matrix that is computed from the receive signal's sample covariance matrix. As a result, an inherent bias arises between the reference covariance matrix and the theoretical reference covariance matrix due to the low SNR.

\subsection{Reconstruction Performance and Estimation Error}
\begin{figure}[hp]
	\centering
	\subfloat[]{\includegraphics[width=0.47\linewidth]{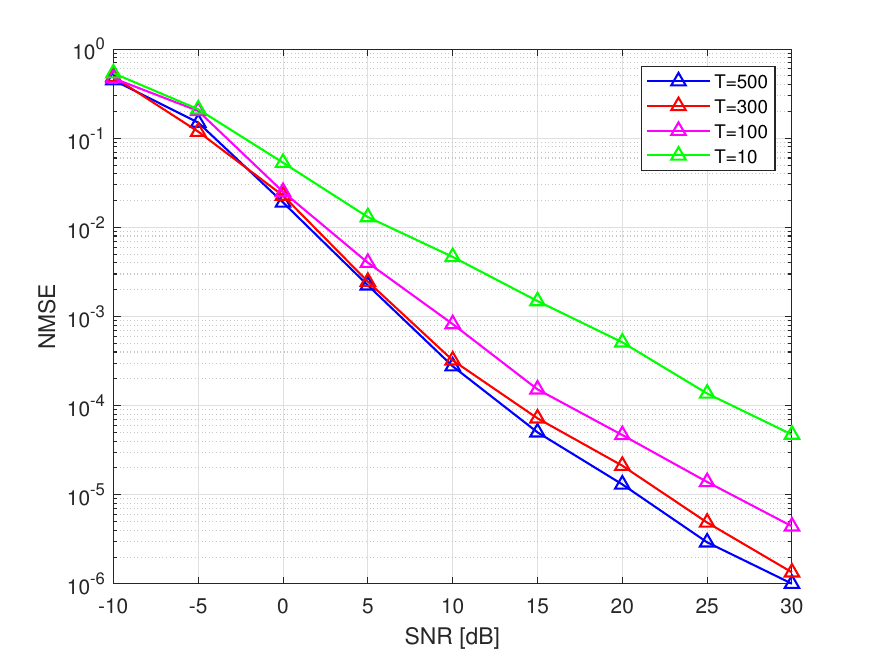}}\hfill
	\subfloat[]{\includegraphics[width=0.47\linewidth]{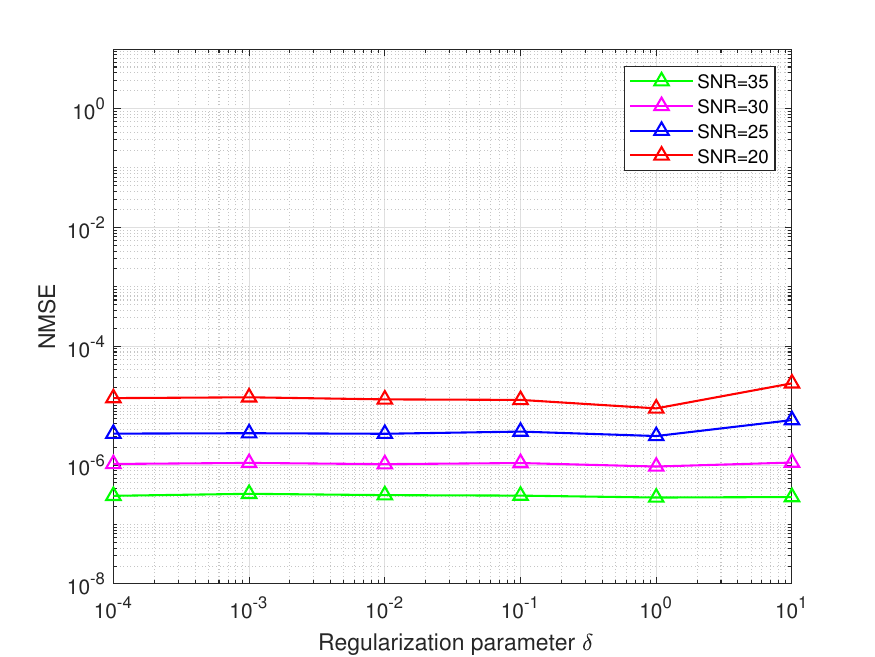}}\\\vspace{-1em}
	\caption{NMSE performance analysis. (a) NMSE  versus SNR. (b) NMSE  versus the regularization parameter.}
	\label{fig5}
\end{figure}
\begin{figure}[hp]
	\centering
	\subfloat[]{\includegraphics[width=0.47\linewidth]{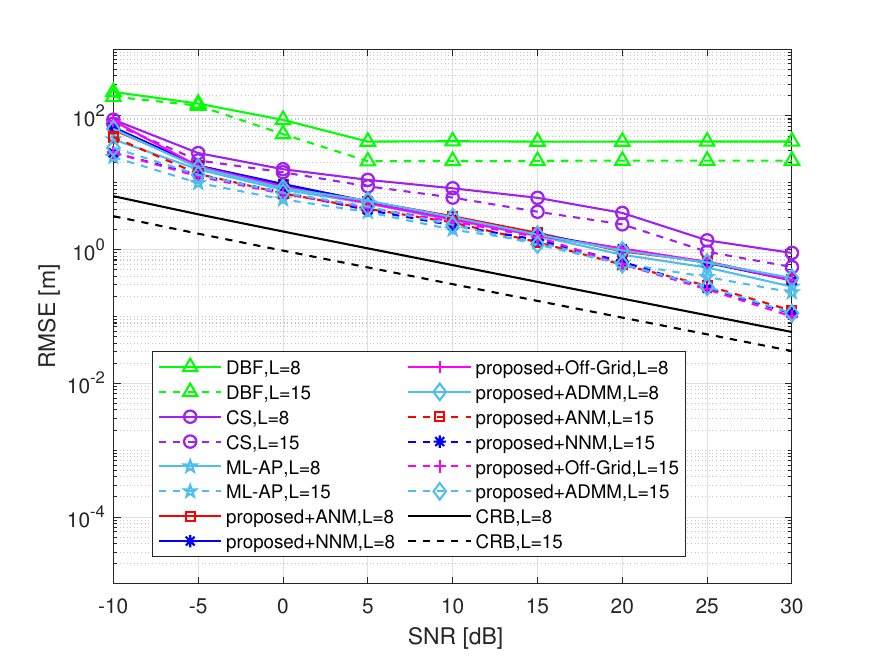}}\hfill
	\subfloat[]{\includegraphics[width=0.47\linewidth]{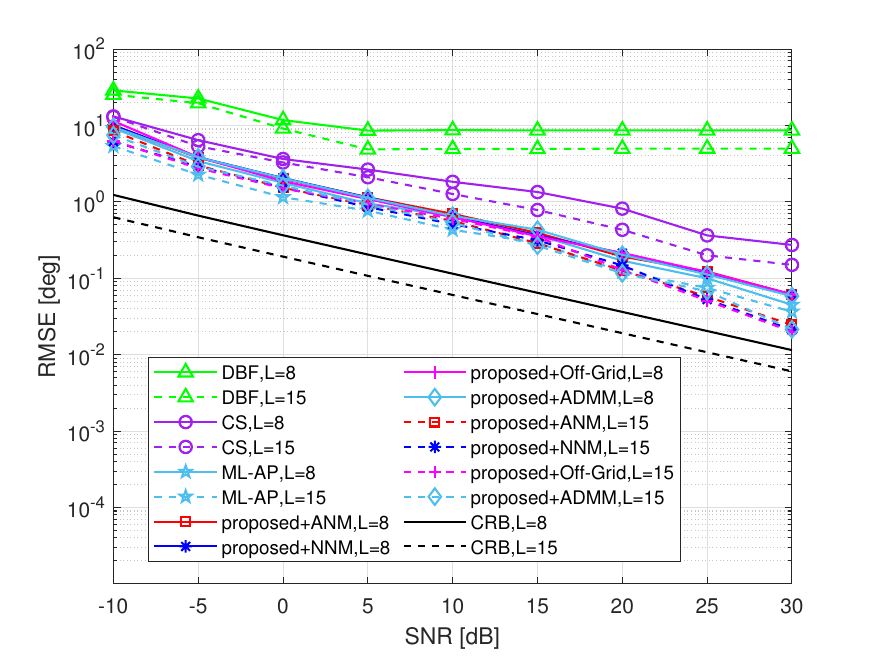}}\\\vspace{-1em}
	\subfloat[]{\includegraphics[width=0.47\linewidth]{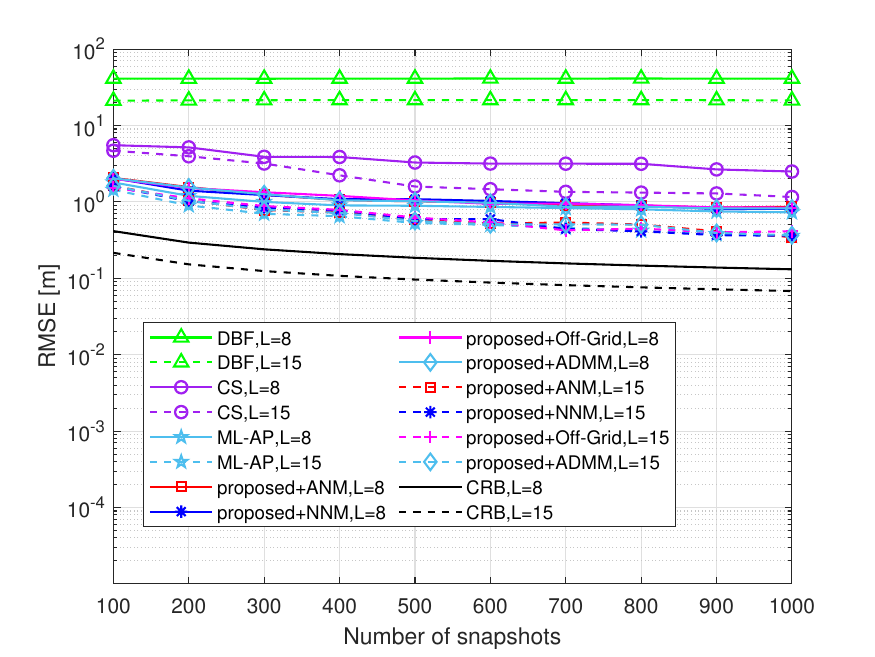}}\hfill
	\subfloat[]{\includegraphics[width=0.47\linewidth]{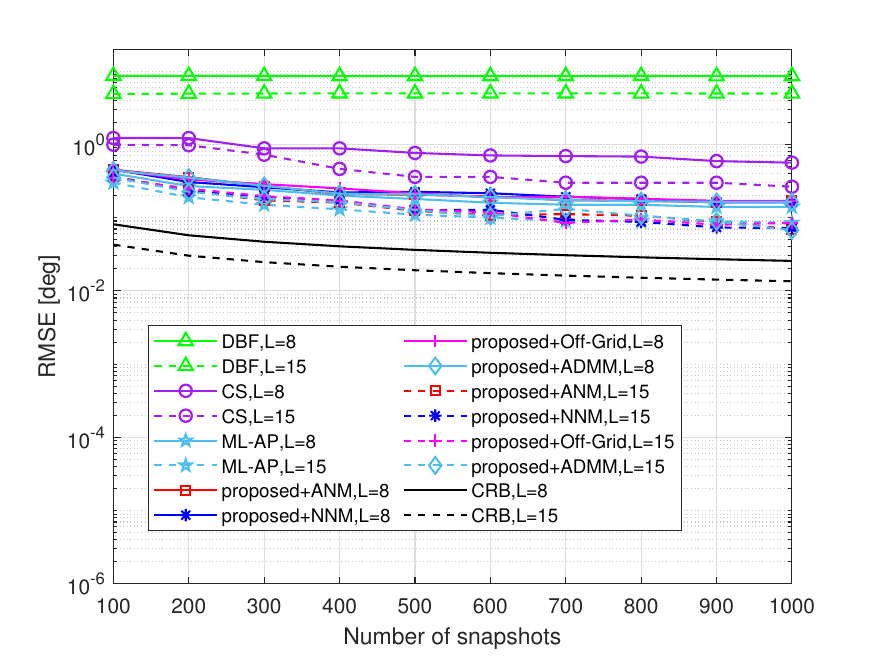}}\\\vspace{-.5em}
	\caption{RMSE performance comparison. (a) RMSE of estimated range versus SNR. (b) RMSE of estimated DoA versus SNR. (c) RMSE of estimated range versus number of snapshots. (d) RMSE of estimated DoA  versus number of snapshots.}
	\label{fig2}
\end{figure}
In this example, we assess accuracy of the estimated  reconstructed equivalent covariance matrix in the proposed algorithm. To evaluate the performance, we employ the normalized mean square error (NMSE) defined in \cite{7833203}, which is given by
\begin{equation} \mathop{\rm{NMSE}}=\frac{1}{Z}\sum_{z=1}^{Z}\frac{\left\Vert\hat{\mathbf{R}}_{\rm{v},\mathit{z}}-\overline{\mathbf{R}}_{\rm{v}}\right\Vert^2_2}{\left\Vert\overline{\mathbf{R}}_{\rm{v}}\right\Vert^2_2},
\end{equation}
where $\hat{\mathbf{R}}_{\rm{v},\mathit{z}}$ is the reconstructed equivalent covariance matrix for the $z$-th Monte Carlo trial, and $\overline{\mathbf{R}}_{\rm{v}}$ is the theoretical equivalent covariance matrix.

The NMSE performance is shown in Fig.~\ref{fig5}. We readily observe that the proposed algorithm achieves higher accuracy in reconstructing the equivalent covariance matrix as either the SNR or the number of snapshots increases. This trend is consistent with the previous analysis of the algorithm's performance. Additionally, the evaluation of the regularization parameter’s impact on recovery performance demonstrates that variations in this parameter do not significantly affect the NMSE results. Therefore, the proposed algorithm exhibits robustness to the regularization parameter setting.

To analytically assess the efficacy of the proposed algorithm for joint range and azimuth angle estimation, we derive the Cram\'er-Rao Bound (CRB) as a statistical criterion \cite{10233702}. The deterministic parameter vector can be written as
$ 	
	\bm{\eta}=\left[\bm{\theta}^{\mathsf{T}},\bm{r}^{\mathsf{T}}\right]^{\mathsf{T}}=\left[\theta_1, \ldots, \theta_K, r_1, \ldots, r_K \right]^{\mathsf{T}}$.
 From \cite{rs14030583}, the Fisher Information Matrix (FIM) of the proposed algorithm depends on the covariance matrix $\mathbf{R}_{\rm{x}}$. Thus, for the parameter vector $\bm{\eta}$, the Fisher information regarding the
  $\tilde{i}$-th and $\tilde{j}$-th parameters can be expressed as

\begin{equation}
	\bm{\Gamma}_{\tilde{i},\tilde{j}}=T \cdot \rm{Tr}\left(\mathbf{R}_{\rm{x}}^{-1}\frac{ \partial \mathbf{R}_{\rm{x}} }{ \partial \eta_{\tilde{\mathit{i}}} }\mathbf{R}_{\rm{x}}^{-1}\frac{ \partial \mathbf{R}_{\rm{x}} }{ \partial \eta_{\tilde{\mathit{j}}} } \right),
\end{equation}
where
\begin{subequations}	
	\begin{align}
		\frac{ \partial \mathbf{R}_{\rm{x}} }{ \partial \theta_{k} }&=p_k\left[	\frac{ \partial \mathbf{a}(\theta_k,r_k)}{ \partial \theta_{k} }\mathbf{a}^{\mathsf{H}}(\theta_k,r_k)+\mathbf{a}(\theta_k,r_k)\frac{ \partial \mathbf{a}^{\mathsf{H}}(\theta_k,r_k)}{ \partial \theta_{k} }\right],\\
		\frac{ \partial \mathbf{R}_{\rm{x}} }{ \partial r_{k} }&=p_k\left[	\frac{ \partial \mathbf{a}(\theta_k,r_k)}{ \partial r_{k} }\mathbf{a}^{\mathsf{H}}(\theta_k,r_k)+\mathbf{a}(\theta_k,r_k)\frac{ \partial \mathbf{a}^{\mathsf{H}}(\theta_k,r_k)}{ \partial r_{k} }\right].
	\end{align}
\end{subequations}

Therefore, the  theoretical lower bound for joint range and azimuth angle estimation of the $k$-th target is given by
\begin{subequations}
	\begin{align}			
		\mathrm{CRB}( \theta_k)=[\bm{\Gamma}^{-1}]_{k,k},\\
		\mathrm{CRB}( r_k)=[\bm{\Gamma}^{-1}]_{k+K,k+K},
	\end{align}
\end{subequations}	
where $[\cdot]_{i,j}$ denotes the matrix element located in the $i$-th row and $j$-th column.

In the following, the root mean square error (RMSE) of joint azimuth angle and range estimation is systematically analyzed as a function of SNR. The experimental scenario comprises two coherent sources positioned at $(-45^\circ,\\200\;\rm{m})$ and $(30^\circ,700\;\rm{m})$. The  RMSE of joint azimuth angle and range estimation is evaluated across a  SNR range of $-10$ dB to $30\;\rm{dB}$, as shown in Figs.~\ref{fig2} (a) and (b). Fig.~\ref{fig2} (a) reveals degraded performance of the proposed algorithm under low SNR conditions, primarily attributed to significant errors in reference covariance matrix estimation. As SNR increases, all algorithms exhibit monotonically decreasing RMSE curves, with the proposed method demonstrating the steepest descent gradient. Moreover, the RMSE of the DBF algorithm tends to stabilize when  the SNR reaches $5\;\rm{dB}$. This is because the resolution of the DBF algorithm is limited by the aperture and bandwidth, resulting in  the SNR saturation phenomenon occurs. In contrast, the proposed algorithm maintains continuous RMSE reduction, achieving an order-of-magnitude improvement over  other  methods (excluding ML-AP) at SNRs exceeding $10\;\rm{dB}$. These results demonstrate the proposed algorithm's effectiveness in resolving coherent signal challenges. Fig.~\ref{fig2} (b) confirms consistent RMSE patterns for both DoA and range estimation, further validating the algorithm's superiority in coherent signal processing. Theoretical analysis indicates that the algorithm's estimation errors asymptotically approach the CRB with increasing SNR.

Next, we investigate the RMSE versus the number of snapshots. The simulation parameters remain consistent with the last example, except that the snapshot count varies from $100$ to $1000$ while the SNR is set at $20\;\rm{dB}$.  Figs.~\ref{fig2} (c) and (d) show the RMSE for joint DoA-range estimation when the number of snapshots varies from $100$  to $1000$. Figs.~\ref{fig2} (c) and (d) suggest that, the RMSE of the DBF algorithm exhibits no significant reduction with increasing number of snapshots, while the RMSE of the proposed algorithm, ML-AP algorithm and CS algorithm continue to decrease. From Figs.~\ref{fig2} (c) and (d), the proposed algorithm maintains the robust performance compared with other algorithms when the number of snapshots changes, which once again proves the efficacy of the proposed algorithm from a statistical perspective.

\subsection{Resolution Probability}

		\begin{figure}[thp]
			\subfloat[]{\includegraphics[width=0.45\linewidth]{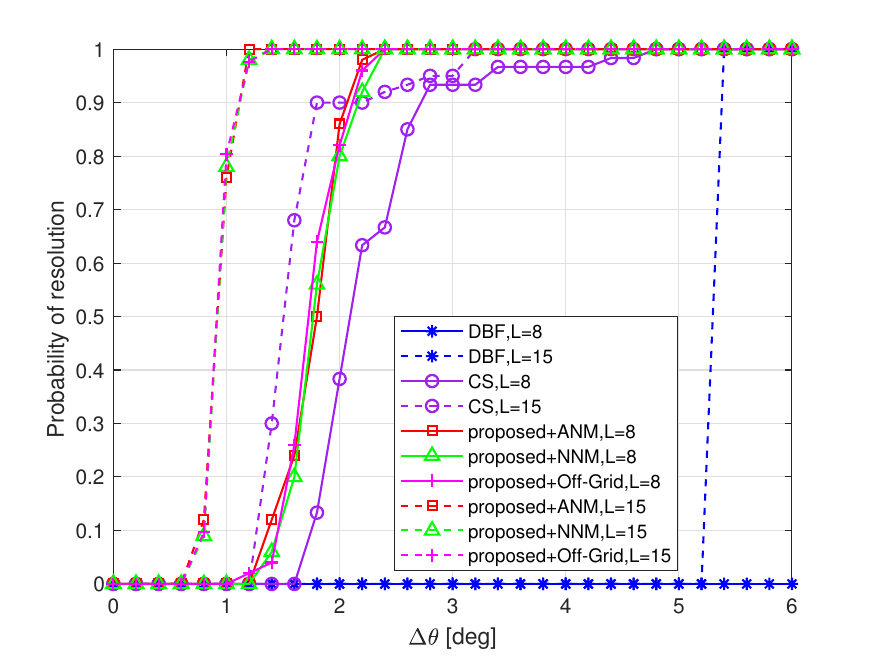}}
			\subfloat[]{\includegraphics[width=0.45\linewidth]{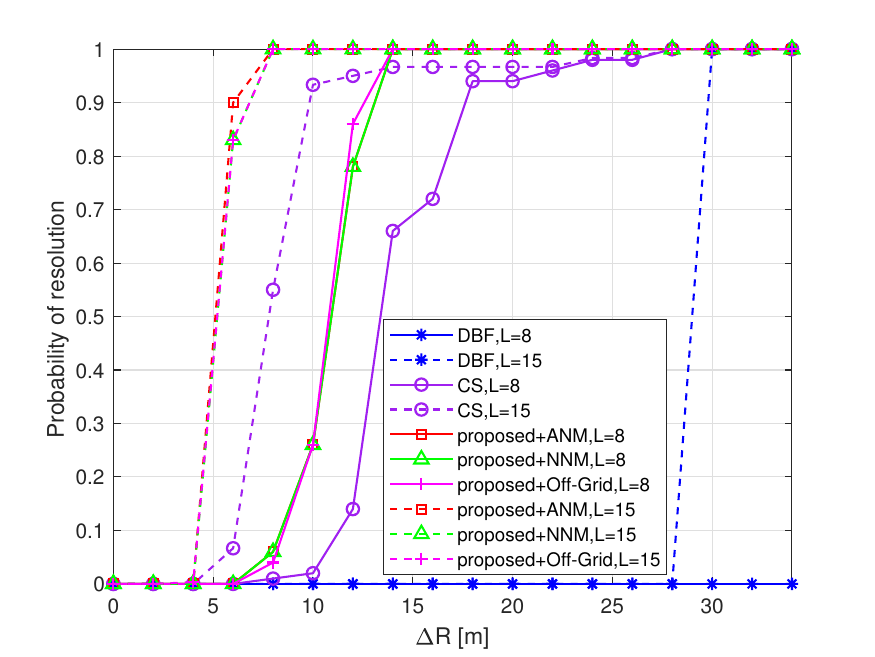}}
			\caption{Resolution probability.   (a) Resolution probability versus $\Delta\theta$. (b) Resolution probability versus $\Delta R$. }
			\label{fig6}
		\end{figure}

In the following simulations, we examine two coherent sources, situated  at $\theta_1 =30^\circ + \Delta\theta/2$ and $\theta_2 =30^\circ - \Delta\theta/2$, both at a range of $500\;\rm{m}$, where $\Delta\theta$ varies from $0^\circ$ to $6^\circ$. The resolution criterion requires both estimated  azimuth angles to satisfy $|\hat\theta_i -\theta_i| < \Delta\theta/2$ ($i =1,2$). The resolution probability is statistically evaluated through $500$ Monte Carlo trials, with the number of snapshots fixed at $500$ and SNR maintained at $20\;{\rm{dB}}$.

Fig.~\ref{fig6} demonstrates the superior azimuth angle and range resolution performance of the proposed algorithm compared to the DBF and CS methods.  Additionally, the performance of all algorithms improves significantly with an increase in the number of array elements. Fig.~\ref{fig6} (a) illustrates the resolution performance of the algorithms for different values of $\Delta\theta$. The proposed algorithm can achieve DoA resolution with almost sure probability when the number of array elements $L=8$ and $\Delta\theta  \geq 2.4^\circ$, or when $L=15$ and $\Delta\theta \geq 1.4^\circ$.

Next, we examine two coherent sources, situated  at $R_1 =500\;\rm{m} + \Delta \mathit{R}/2$ and $R_2 =500\;\rm{m} - \Delta \mathit{R}/2$, both with a DoA of $0^\circ$, where $\Delta R$ varies from $0\;\rm{m}$ to $34\;\rm{m}$. The resolution criterion requires both estimated  ranges to satisfy $|\hat R_i -R_i| < \Delta R/2$ ($i =1,2$). Fig.~\ref{fig6} (b) shows the range resolution performance of the algorithms for different values of $\Delta R$. The proposed algorithm demonstrates better range resolution performance than both the DBF and CS algorithms. The proposed algorithm can achieve range resolution with almost sure probability when the number of array elements $L=8$ and $\Delta R \geq 12\;\rm{m}$, or when $L=15$ and $\Delta R \geq 6\;\rm{m}$.

\subsection{Computational Complexity}
\begin{figure}[thp]
	\subfloat[]{\includegraphics[width=0.45\linewidth]{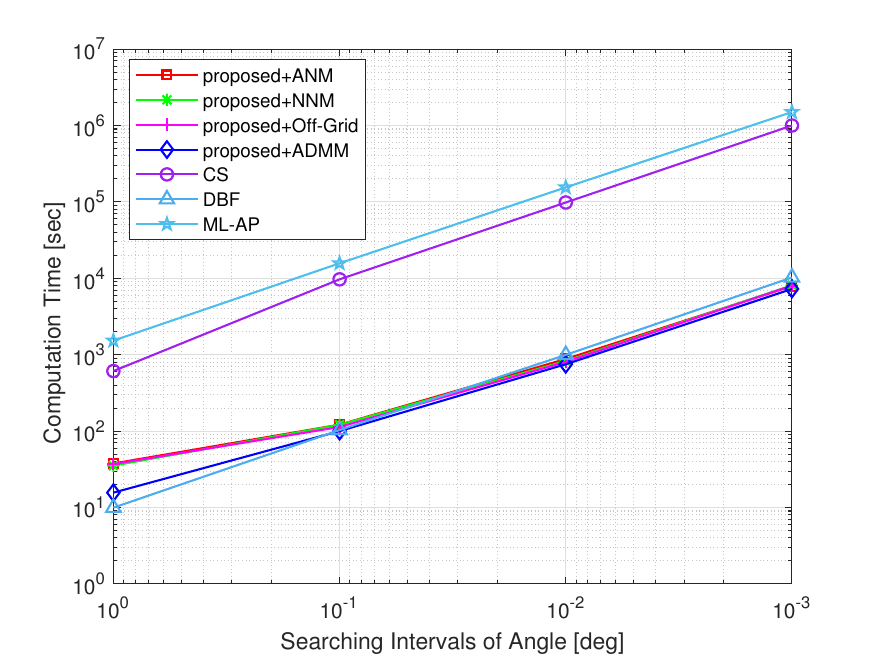}}
	\subfloat[]{\includegraphics[width=0.45\linewidth]{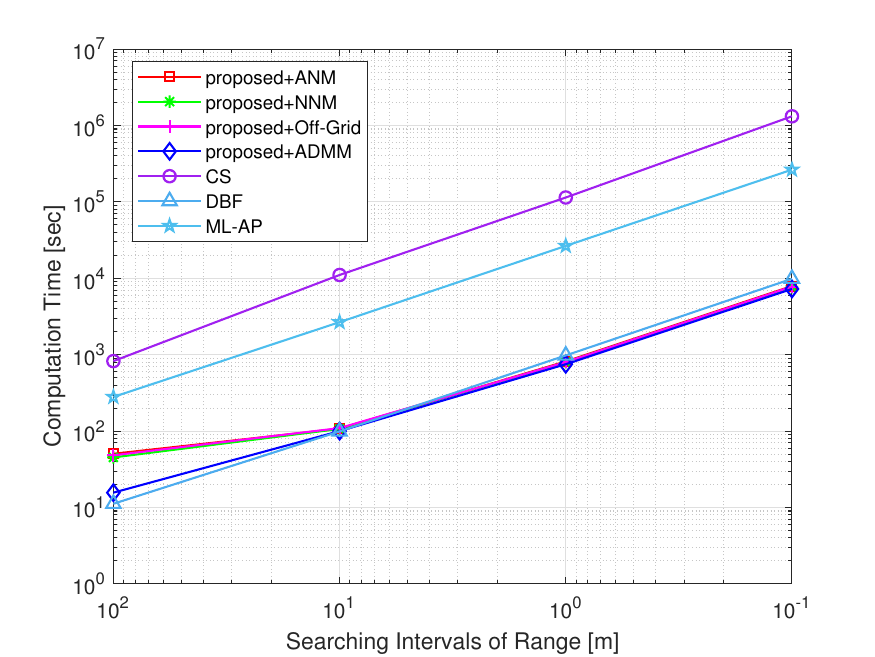}}
	\caption{Computation time comparison with different sampling interval. The number of snapshots is fixed at $500$.  (a) Computation time versus angle searching intervals. (b) Computation time versus range searching intervals.}
	\label{fig7}
\end{figure}	
In the final subsection, we evaluate the computational efficiency of the tested algorithms by comparing their execution times across $100$ Monte Carlo simulations, performed on a 13th Gen Intel(R) Core(TM) i7-13700K $3.40\;{\rm{GHz}}$ CPU and $16\;{\rm{GB}}$ RAM. The number of iterations for the ML-AP algorithm is set to $50$. Fig.~\ref{fig7} (a) shows the computation time as a function of angle searching intervals, with the range searching interval fixed at $10\;\rm{m}$. Fig.~\ref{fig7} (b) shows the computation time as a function of range searching intervals, with the angle searching interval fixed at $0.1^\circ$. From these figures, we observe that the computational complexities of the DBF, CS, and ML-AP algorithms increase linearly as the angle/range searching interval decreases. The CS and ML-AP algorithms exhibit significantly higher computational complexities, roughly $20$ times higher than the DBF and proposed algorithm. Specifically, in the case of a relatively large angle/range searching interval, the proposed algorithm exhibits higher computational complexity compared to the DBF algorithm. This is primarily due to the computational load in Step $6$ of the proposed algorithm. However, as the searching interval decreases, the proposed algorithm progressively exhibits computational superiority over the DBF algorithm, as the complexity is primarily governed by Step $7$ at this point. Moreover,  the ADMM framework replaces the  optimization in conventional ANM algorithms through iterative updates, mitigating computational demands while preserving estimation accuracy.
\begin{figure}[h]
	\centering
	\includegraphics[width=0.5\linewidth]{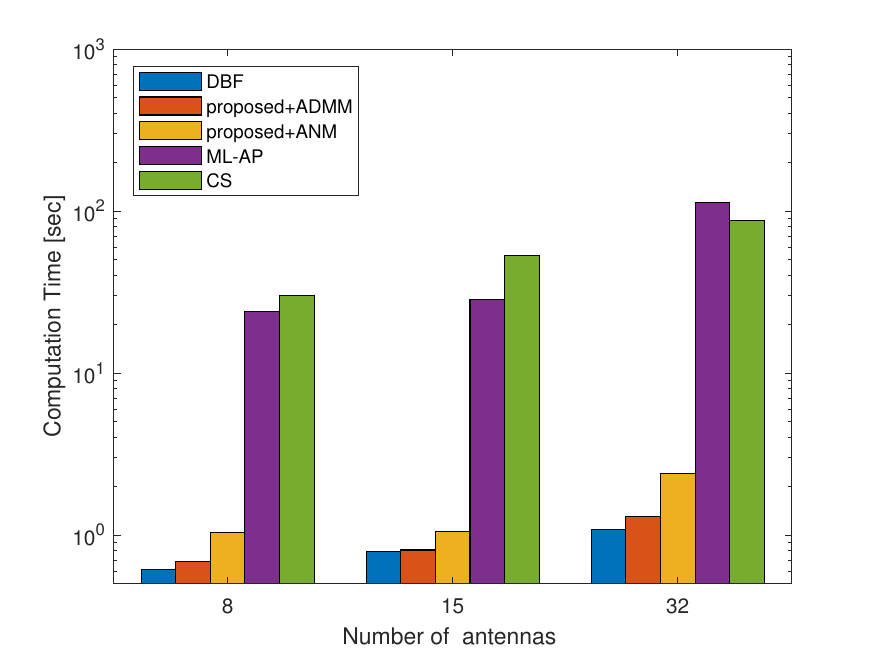}
	\caption{Comparison of average computation time  with different antenna counts ($T=300$).}
	\label{MODEL22}
\end{figure}

To assess the differences in computational complexity among algorithms with varying array element counts, we fix both angular and range searching intervals to $1^\circ$ and $1\;\rm{m}$, respectively, and evaluate algorithm performance with 8-, 15-, and 32-element arrays. As demonstrated  in Fig. \ref{MODEL22}, the ADMM-based algorithm achieves  lower computational complexity than the ANM-based method with increasing array elements, both substantially outperforming the CS and ML-AP algorithms.
This efficiency enhancement enables deployment in real-time and large-scale signal processing scenarios.

\section{Conclusion}
\label{s5}

This paper presents a novel covariance matrix reconstruction framework for joint DoA-range estimation of coherent signals using non-uniform FDAs. The key innovation lies in the design of an equivalent covariance matrix whose rank depends solely on the number of signal sources, effectively decoupling the estimation performance from signal coherence. By leveraging binary masking to recover the Hermitian-Toeplitz structure and employing atomic norm minimization for resolution enhancement, the proposed method achieves full decoherence while preserving array aperture. Moreover, the ADMM framework further enhances computational efficiency by employing closed-form solution updates, which preserve the precision of joint DoA-range estimation while significantly reducing computational complexity. Theoretical analysis establishes a guaranteed error bound for matrix reconstruction, and numerical simulations demonstrate significant advantages of the proposed method in terms of spatial resolution, computational efficiency, and robust performance. This framework opens new possibilities for FDA-based practical radar systems operating in complex electromagnetic environments, particularly where coherent interference and aperture constraints coexist. Future work will extend the methodology to wideband signals and dynamic array configurations.

\section*{Declaration of Competing Interest}

The authors declare that they have no known competing financial interests or personal relationships that could have appeared to influence the work reported in this paper.

\section*{CRediT Authorship Contribution Statement}

\textbf{Feng Shi:} Investigation, Software, Writing - Original Draft. \textbf{Shengheng Liu:} Conceptualization, Methodology, Writing - Original Draft, Writing - Review \& Editing, Supervision, Funding acquisition. \textbf{Hao Chi Zhang:} Conceptualization, Methodology, Resources, Funding acquisition. \textbf{Kaiyan Xu:} Visualization, Data Curation, Writing - Review \& Editing. \textbf{Le Peng Zhang:} Investigation, Data Curation. \textbf{Qi Yang:} Resources, Writing - Review \& Editing.

\section*{Acknowledgment}

This work was supported in part by the Fundamental Research Funds for the Central Universities under Grant No. 2242023R40005.

\bibliographystyle{ieeetr}
\bibliography{sn-bibliography}

\newpage

\section*{Appendix}

In this Appendix, we present the proof Theorem 1 and derive the closed-form solutions of ADMM for the SDP problem.

\subsection{Proof of Theorem 1}

The discrepancy between the observed correlation values in the matrix ${\tilde{\mathbf{R}}}_{\rm{v}}$ and the reconstructed covariance matrix $\hat{\mathbf{R}}_{\rm{v}}\circ\mathbf{G}$ can be expressed as the fitting error:
\begin{equation}
	\begin{aligned}				\left\Vert\hat{\mathbf{R}}_{\rm{v}}\circ\mathbf{G}-{\tilde{\mathbf{R}}}_{\rm{v}}\right\Vert_{\rm{F}}^2
		&=	\left\Vert\hat{\mathbf{R}}_{\rm{v}}\circ\mathbf{G}-\overline{\mathbf{R}}_{\rm{v}}\circ\mathbf{G}+\overline{\mathbf{R}}_{\rm{v}}\circ\mathbf{G}-{\tilde{\mathbf{R}}}_{\rm{v}}\right\Vert_{\rm{F}}^2
		\\&=	\left\Vert\hat{\mathbf{R}}_{\rm{v}}\circ\mathbf{G}-\overline{\mathbf{R}}_{\rm{v}}\circ\mathbf{G}\right\Vert_{\rm{F}}^2+\left\Vert\overline{\mathbf{R}}_{\rm{v}}\circ\mathbf{G}-{\tilde{\mathbf{R}}}_{\rm{v}}\right\Vert_{\rm{F}}^2\\
		&\quad+2\left\langle\hat{\mathbf{R}}_{\rm{v}}\circ\mathbf{G}-\overline{\mathbf{R}}_{\rm{v}}\circ\mathbf{G},\overline{\mathbf{R}}_{\rm{v}}\circ\mathbf{G}-{\tilde{\mathbf{R}}_{\rm{v}}} \right\rangle_{\rm{F}},
	\end{aligned}
	\label{31}
\end{equation}
where $\left\langle \cdot, \cdot \right\rangle_{\rm{F}}$ denotes the Frobenius inner product. Here, $\overline{\mathbf{R}}_{\rm{v}}$ is the theoretical equivalent covariance matrix. Since $\hat{\mathbf{R}}_{\rm{v}}$ is the optimal solution obtained by solving the optimization problem defined in \eqref{21}, we arrive at
\begin{equation}
	\begin{aligned}				\left\Vert\hat{\mathbf{R}}_{\rm{v}}\circ\mathbf{G}-{\tilde{\mathbf{R}}}_{\rm{v}}\right\Vert_{\rm{F}}^2-\left\Vert\overline{\mathbf{R}}_{\rm{v}}\circ\mathbf{G}-{\tilde{\mathbf{R}}}_{\rm{v}}\right\Vert_{\rm{F}}^2 \leq 2\delta\rm{Tr}(\overline{\mathbf{R}}_{\rm{v}})-2\delta\rm{Tr}(\hat{\mathbf{R}}_{\rm{v}}).
	\end{aligned}
	\label{32}
\end{equation}
Applying the Cauchy-Schwarz inequality to the Frobenius inner product term and yield
\begin{equation}
	\begin{aligned}			\left\langle\hat{\mathbf{R}}_{\rm{v}}\circ\mathbf{G}-\overline{\mathbf{R}}_{\rm{v}}\circ\mathbf{G},\overline{\mathbf{R}}_{\rm{v}}\circ\mathbf{G}-{\tilde{\mathbf{R}}_{\rm{v}}} \right\rangle_{\rm{F}}
		\leq			\left\Vert\hat{\mathbf{R}}_{\rm{v}}\circ\mathbf{G}-\overline{\mathbf{R}}_{\rm{v}}\circ\mathbf{G}\right\Vert_{\rm{F}}\left\Vert\overline{\mathbf{R}}_{\rm{v}}\circ\mathbf{G}-{\tilde{\mathbf{R}}_{\rm{v}}}\right\Vert_{\rm{F}}.
	\end{aligned}
	\label{33}
\end{equation}
We substitute this into the previous equation and arrive at
\begin{equation}
	\begin{aligned}				&\left\Vert\hat{\mathbf{R}}_{\rm{v}}\circ\mathbf{G}-\overline{\mathbf{R}}_{\rm{v}}\circ\mathbf{G}\right\Vert_{\rm{F}}^2			\\&=\left\Vert\hat{\mathbf{R}}_{\rm{v}}\circ\mathbf{G}-{\tilde{\mathbf{R}}}_{\rm{v}}\right\Vert_{\rm{F}}^2-\left\Vert\overline{\mathbf{R}}_{\rm{v}}\circ\mathbf{G}-{\tilde{\mathbf{R}}}_{\rm{v}}\right\Vert_{\rm{F}}^2				-2\left\langle\hat{\mathbf{R}}_{\rm{v}}\circ\mathbf{G}-\overline{\mathbf{R}}_{\rm{v}}\circ\mathbf{G},\overline{\mathbf{R}}_{\rm{v}}\circ\mathbf{G}-{\tilde{\mathbf{R}}_{\rm{v}}} \right\rangle_{\rm{F}}
		\\&\leq			\left\Vert\hat{\mathbf{R}}_{\rm{v}}\circ\mathbf{G}-\overline{\mathbf{R}}_{\rm{v}}\circ\mathbf{G}\right\Vert_{\rm{F}}\left\Vert\overline{\mathbf{R}}_{\rm{v}}\circ\mathbf{G}-{\tilde{\mathbf{R}}_{\rm{v}}}\right\Vert_{\rm{F}}+2\delta\rm{Tr}(\overline{\mathbf{R}}_{\rm{v}})-2\delta\rm{Tr}(\hat{\mathbf{R}}_{\rm{v}}).
	\end{aligned}
	\label{34}
\end{equation}

Given that the reconstructed covariance matrix $\hat{\mathbf{R}}_{\rm{v}}$ is an SDP matrix, it follows that $\text{Tr}(\hat{\mathbf{R}}_{\rm{v}}) \geq 0$. Subsequently, based on the equations presented in \eqref{36} and \eqref{37}, the relationship described in Equation \eqref{34} can be further extended as
\begin{equation}
	\begin{aligned} \left\Vert\hat{\mathbf{R}}_{\rm{v}}\circ\mathbf{G}-\overline{\mathbf{R}}_{\rm{v}}\circ\mathbf{G}\right\Vert_{\rm{F}}^2\leq 2\delta\left\Vert\hat{\mathbf{R}}_{\rm{v}}\circ\mathbf{G}-\overline{\mathbf{R}}_{\rm{v}}\circ\mathbf{G}\right\Vert_{\rm{F}}+2\delta\rm{Tr}(\overline{\mathbf{R}}_{\rm{v}}).
	\end{aligned}
	\label{38}
\end{equation}
Factorization of quadratic inequality \eqref{38} gives
\begin{equation}
	\begin{aligned}	
		\left(\left\Vert\hat{\mathbf{R}}_{\rm{v}}\circ\mathbf{G}-\overline{\mathbf{R}}_{\rm{v}}\circ\mathbf{G}\right\Vert_{\rm{F}}-\delta-\sqrt{\delta^2+2\delta\rm{Tr}(\overline{\mathbf{R}}_{\rm{v}})}\right)\\
		\cdot
		\left(\left\Vert\hat{\mathbf{R}}_{\rm{v}}\circ\mathbf{G}-\overline{\mathbf{R}}_{\rm{v}}\circ\mathbf{G}\right\Vert_{\rm{F}}-\delta+\sqrt{\delta^2+2\delta\rm{Tr}(\overline{\mathbf{R}}_{\rm{v}})}\right)\leq0.
	\end{aligned}
	\label{39}
\end{equation}

Hence, we have
\begin{equation}
	\begin{aligned}	
		\left\Vert\hat{\mathbf{R}}_{\rm{v}}\circ\mathbf{G}-\overline{\mathbf{R}}_{\rm{v}}\circ\mathbf{G}\right\Vert_{\rm{F}}\leq \delta+\sqrt{\delta^2+2\delta\rm{Tr}(\overline{\mathbf{R}}_{\rm{v}})}.
	\end{aligned}
	\label{40}
\end{equation}
$\hfill\blacksquare$

\subsection{Closed-form solutions of ADMM}
In order to obtain  closed-form solutions, the augmented Lagrangian in \eqref{e25} can be rewritten as
\begin{equation}	\mathcal{L}(\mathbf{R},\mathbf{U},\mathbf{\Lambda})\!=\!\frac{1}{2}\left\Vert\mathbf{R}\circ\mathbf{G}-{\tilde{\mathbf{R}}}_{\rm{v}}\right\Vert_{\rm{F}}^2 +\delta \mathrm{Tr}(\mathbf{U})\!-\!\frac{1}{2\rho}\left\Vert\mathbf{\Lambda}\right\Vert_{\rm{F}}^2+\frac{\rho}{2}\left\Vert\mathbf{U}-\mathbf{R}+\rho^{-1}\mathbf{\Lambda}\right\Vert_{\rm{F}}^2,
	\label{e29}
\end{equation}
the closed-form solutions are derived by differentiating
with respect to each optimization variable \cite{10.1561/2200000016}. Then the implementation of ADMM involves the following iterative updates:
\begin{subequations}	
	\begin{align}
		\mathbf{R}^{(n_{\mathrm{iter}}+1)}=\mathop{\rm{arg}}	\min\limits_{\mathbf{R}}\mathcal{L}\left(\mathbf{R},\mathbf{U}^{(n_{\mathrm{iter}})},\mathbf{\Lambda}^{(n_{\mathrm{iter}})}\right),\\
		\mathbf{U}^{(n_{\mathrm{iter}}+1)}=\mathop{\rm{arg}}	\min\limits_{\mathbf{U}\succeq0}\mathcal{L}\left(\mathbf{R}^{(n_{\mathrm{iter}}+1)},\mathbf{U},\mathbf{\Lambda}^{(n_{\mathrm{iter}})}\right),
		\label{e27}\\
		\mathbf{\Lambda}^{(n_{\mathrm{iter}}+1)}=\mathbf{\Lambda}^{(n_{\mathrm{iter}})}+\rho\left(\mathbf{U}^{(n_{\mathrm{iter}}+1)}-\mathbf{R}^{(n_{\mathrm{iter}}+1)}\right),
		\label{e28}
		\end{align}
		\end{subequations}	
where $(\cdot)^{(n_{\mathrm{iter}})}$ denotes the respective value of the variables in the $n_{\mathrm{iter}}$-th iteration of the ADMM. Each optimization problem of the ADMM can be computed in a closed-form iteratively until convergence. Thus, the optimization result of the SDP problem \eqref{21} can be obtained by iterations of several closed-form solutions.

Concretely, the closed-form solution for each  variable is derived by fixing other variables.  First, we derive the solution of $\mathbf{R}$
\begin{equation}
	\begin{aligned}
		\frac{ \partial }{ \partial \mathbf{R} }&\mathcal{L}\left(\mathbf{R},\mathbf{U}^{(n_{\mathrm{iter}})},\mathbf{\Lambda}^{(n_{\mathrm{iter}})}\right)\\&=\frac{ \partial\frac{1}{2}\left\Vert\mathbf{R}\circ\mathbf{G}-{\tilde{\mathbf{R}}}_{\rm{v}}\right\Vert_{\rm{F}}^2 }{ \partial \mathbf{R} }+\frac{\partial \frac{\rho}{2}\left\Vert\mathbf{U}^{(n_{\mathrm{iter}})}-\mathbf{R}+\rho^{-1}\mathbf{\Lambda}^{(n_{\mathrm{iter}})}\right\Vert_{\rm{F}}^2}{ \partial \mathbf{R} }\\
		&=\frac{ \partial\frac{1}{2}\left\Vert\mathbf{R}\circ\mathbf{G}-{\tilde{\mathbf{R}}}_{\rm{v}}\right\Vert_{\rm{F}}^2 }{ \partial \mathbf{R} }-\rho\left(\mathbf{U}^{(n_{\mathrm{iter}})}-\mathbf{R}+\rho^{-1}\mathbf{\Lambda}^{(n_{\mathrm{iter}})}\right).
	\end{aligned}
	\label{e30}
\end{equation}

 Moreover, the Frobenius norm term $\frac{1}{2}\left\Vert\mathbf{R}\circ\mathbf{G}-{\tilde{\mathbf{R}}}_{\rm{v}}\right\Vert_{\rm{F}}^2 $  can be vectorized as $\frac{1}{2}\left\Vert\rm{vec}(\mathbf{R})\circ\rm{vec}(\mathbf{G})-\rm{vec}({\tilde{\mathbf{R}}}_{\rm{v}})\right\Vert_{2}^2 $, where $\rm{vec}(\cdot)$ denotes the vectorization operator. Thus, the derivative with respect to $\rm{vec}(\mathbf{R})$ is
\begin{equation}
\frac{\partial\frac{1}{2}\left\Vert\rm{vec}(\mathbf{R})\!\circ\!\rm{vec}(\mathbf{G})\!-\!\rm{vec}({\tilde{\mathbf{R}}}_{\rm{v}})\right\Vert_{2}^2}{\partial \rm{vec}(\mathbf{R} )} \! = \! \rm{vec}(\mathbf{G})\circ\left[\rm{vec}(\mathbf{R})\!\circ\!\rm{vec}(\mathbf{G})\!-\!\rm{vec}({\tilde{\mathbf{R}}}_{\rm{v}})\right].
\label{e31}
\end{equation}
Reorganizing \eqref{e31} into matrix form, the first term of \eqref{e30} can be reformulated as
\begin{equation}
	\begin{aligned}
		\frac{ \partial\frac{1}{2}\left\Vert\mathbf{R}\circ\mathbf{G}-{\tilde{\mathbf{R}}}_{\rm{v}}\right\Vert_{\rm{F}}^2 }{ \partial \mathbf{R} }=\mathbf{G}\circ\left(\mathbf{R}\circ\mathbf{G}-\tilde{\mathbf{R}}_{\rm{v}}\right)=\mathbf{G}\circ\left(\mathbf{R}-\tilde{\mathbf{R}}_{\rm{v}}\right).
	\end{aligned}
	\label{e32}
\end{equation}

Then,  we take the partial derivative of \eqref{e29} with respect to $\mathbf{R}$ at the $(n_{\mathrm{iter}}+1)$-th iteration and force it equal to zero. The closed-form solution of $\mathbf{R}$ is given by
\begin{equation}
	\begin{aligned}
		\mathbf{R}^{(n_{\mathrm{iter}}+1)}=\left[-\mathbf{G}\circ\tilde{\mathbf{R}}_{\rm{v}}-\rho\left(\mathbf{U}^{(n_{\mathrm{iter}})}+\rho^{-1}\mathbf{\Lambda}^{(n_{\mathrm{iter}})}\right)\right]\circ(-\rho\mathbf{J}-\mathbf{G})^-,
	\end{aligned}
	\label{e33}
\end{equation}
where $((-\rho\mathbf{J}-\mathbf{G})^-)_{i,j}=\frac{1}{((-\rho\mathbf{J}-\mathbf{G}))_{i,j}}$.

Next, we derive a closed-form solution for $\mathbf{U}$. In  \eqref{e29}, the term related to $\mathbf{U}$ is only $\frac{\rho}{2}\left\Vert\mathbf{U}-\mathbf{R}+\rho^{-1}\mathbf{\Lambda}\right\Vert_{\rm{F}}^2+\delta \mathrm{Tr}(\mathbf{U})$. Based on \eqref{e27} and \eqref{e29}, let $ \mathcal{U}^{(n_{\mathrm{iter}})}=\mathbf{R}^{(n_{\mathrm{iter}}+1)}-\rho^{-1}\mathbf{\Lambda}^{(n_{\mathrm{iter}})}-\delta \mathbf{I}=\mathbf{E}^{(n_{\mathrm{iter}})}\mathbf{\Sigma}^{(n_{\mathrm{iter}})}\mathbf{E}^{(n_{\mathrm{iter}}){\mathsf{H}} }$ be its eigenvalue
decomposition, we have the update of $\mathbf{U}$ at the $(n_{\mathrm{iter}}+1)$-th iteration as
\begin{equation}
	\begin{aligned}
		\mathbf{U}^{(n_{\mathrm{iter}}+1)}=\mathbf{E}^{(n_{\mathrm{iter}})}\mathbf{\Sigma}_+^{({n_{\mathrm{iter}}})}\mathbf{E}^{(n_{\mathrm{iter}}){\mathsf{H}} },
	\end{aligned}
	\label{e34}
\end{equation}
where $\mathbf{\Sigma}_+^{(n_{\mathrm{iter}})}$ is obtained by setting all negative eigenvalues of   $\mathbf{\Sigma}^{(n_{\mathrm{iter}})}$ to zero.
$\hfill\blacksquare$

\end{document}